\documentclass[conference,compsoc]{IEEEtran}

\usepackage{tikz}
\usepackage{xspace}

\usepackage{amssymb}
\usepackage{multirow}
\usepackage{tabularx}

\newcommand{\tool}[0]{\textsc{MatNova}\xspace}
\newcommand{\framework}[0]{Framework}
\usepackage{amsmath}
\usepackage{amsthm}
\usepackage{mathtools}
\usepackage{mdframed}
\usepackage{booktabs}
\usepackage{makecell}
\usepackage{enumitem}

\usepackage{caption}
\renewcommand{\tablename}{Table}

\PassOptionsToPackage{hyphens}{url}
\usepackage{hyperref}
\usepackage[capitalise,noabbrev]{cleveref}

\makeatletter
\@ifundefined{theorem}    {\newtheorem{theorem}{Theorem}}{}
\@ifundefined{definition} {\newtheorem{definition}{Definition}}{}
\makeatother

\newcommand{\bin}{\{0,1\}}
\newcommand{\bbZ}{\mathbb{Z}}
\newcommand{\bbF}{\mathbb{F}}
\newcommand{\secpar}{\lambda}
\newcommand{\statpar}{\kappa}
\newcommand{\arr}[1]{\ensuremath{\boldsymbol{#1}}\xspace}
\newcommand{\ashare}[1]{[\![ #1 ]\!]}
\newcommand{\xshare}[1]{\langle #1 \rangle}
\newcommand{\aushare}[1]{\langle\!\langle #1 \rangle\!\rangle}

\newcommand{\ringR}{\mathcal{R}}
\newcommand{\ringsize}[0]{M}
\newcommand{\Ztwo}[1]{\bbZ_{2^{#1}}}

\newcommand{\phimap}{\phi}

\newcommand{\Troy}{Troy}

\newcommand{\trip}[1]{\ensuremath{\mathsf{TRIP}^{#1}}\xspace}
\newcommand{\iptrip}[2]{\ensuremath{\mathsf{IP\text{-}T}_{#2}^{#1}}}
\newcommand{\ippcg}[2]{\ensuremath{\mathsf{PCG\text{-}IP\text{-}T}_{{#2}}^{#1}}}
\newcommand{\iptripR}[2]
{\ensuremath{\mathsf{IP\text{-}TRIP}_{#1,#2}}}
\newcommand{\PCG}{\ensuremath{\mathsf{PCG}}\xspace}
\newcommand{\PRG}{\ensuremath{\mathsf{PRG}}\xspace}
\newcommand{\DPF}{\ensuremath{\mathsf{DPF}}\xspace}
\newcommand{\FSS}{\ensuremath{\mathsf{FSS}}\xspace}
\newcommand{\SPFSS}{\ensuremath{\mathsf{SPFSS}}\xspace}
\newcommand{\SPFSSdpf}{\ensuremath{\mathsf{SPFSS}_{\mathsf{DPF}}}\xspace}
\newcommand{\DSSD}{\ensuremath{\mathsf{QA\text{-}DSSD}}\xspace}
\newcommand{\QASD}{\ensuremath{\mathsf{QA\text{-}SD}}\xspace}

\newcommand{\Gen}{\ensuremath{\mathsf{Gen}}}
\newcommand{\Expand}{\ensuremath{\mathsf{Expand}}}
\newcommand{\Eval}{\ensuremath{\mathsf{Eval}}}
\newcommand{\FullEval}{\ensuremath{\mathsf{FullEval}}}

\newcommand{\RSample}{\mathsf{RSample}}
\newcommand{\sample}{\overset{\$}{\leftarrow}}
\newcommand{\Lunif}{\ensuremath{\mathcal{L}^{\mathsf{unif}}}}
\newcommand{\Lreg}{\ensuremath{\mathcal{L}^{\mathsf{reg}}}}
\newcommand{\Adist}[2]{\mathcal{A}_{#1}(#2)}
\newcommand{\AprimeDist}[4]{\mathcal{A}'_{#1}(#2,#3,#4)}
\newcommand{\Ldist}[3]{\mathcal{L}_{#1}(#2,#3)}

\newcommand{\correlation}{\mathcal{C}}
\newcommand{\indist}{\approx_c}

\newcommand{\bigO}{\ensuremath{\mathcal{O}}}
\newcommand{\ipdim}{k}
\newcommand{\mmdim}{k}

\newcommand{\colS}{s^{*}}

\newcommand{\colE}{e^{*}}

\newcommand{\mmpcg}[4]{\ensuremath{\mathsf{PCG\text{-}MM\text{-}T}_{#2,#3,#4}}^{#1}}

\newcommand{\mmtrip}[4]{\ensuremath{\mathsf{MM}_{#2,#3,#4}^{#1}}}
\newcommand{\mmtripsq}[2]{\ensuremath{\mathsf{MM}_{#2}^{#1}}}

\newcommand{\DPFKeygen}{\ensuremath{\Pi_{\mathsf{DPF\text{-}Keygen}}}}

\begin{document}

\title{MatNova: Asymptotically Efficient Matrix Triple PCGs with GPU Acceleration
}

\makeatletter
\newcommand{\linebreakand}{%
  \end{@IEEEauthorhalign}
  \hfill\mbox{}\par
  \mbox{}\hfill\begin{@IEEEauthorhalign}
}
\makeatother
\author{
\IEEEauthorblockN{Neha Jawalkar}
\IEEEauthorblockA{Indian Institute of Science, India\\
jawalkarp@iisc.ac.in}
\and
\IEEEauthorblockN{Nishanth Chandran}
\IEEEauthorblockA{Microsoft Research, India\\
nichandr@microsoft.com}
\linebreakand
\IEEEauthorblockN{Divya Gupta}
\IEEEauthorblockA{Microsoft Research, India\\
divya.gupta@microsoft.com}
\and
\IEEEauthorblockN{Arkaprava Basu}
\IEEEauthorblockA{Indian Institute of Science, India\\
arkapravab@iisc.ac.in}
}

\maketitle

\begin{abstract}
Efficient secure two-party computation (2PC) relies on
correlated randomness.
Pseudorandom correlation generators (PCGs) provide an efficient
way to generate it from short correlated seeds that parties
expand locally.
Although practical PCGs exist for simple correlations such as
oblivious linear evaluation (OLE), generating more complex
correlations, such as the matrix triples needed for secure
machine learning and data analytics, remains costly.
    
We present a novel PCG construction for matrix triples that
reduces seed size by at least a factor of $k$, where $k$ is
the matrix dimension, and computational cost by a factor of
$r\log k$, where $r$ is a parameter that can be set to $64$.
For $2048$ instances of $512\times512$ matrix triples, our
construction achieves a $3000\times$ reduction in seed size and
requires $360\times$  fewer field operations than the best prior
PCG construction, due to Li et al. (Eurocrypt 2025).
We further extend our construction to support convolution
triples and authenticated matrix triples.

We present MatNova, the first implementation of a PCG for
matrix triples, with optimized CPU and GPU implementations
of our construction.
Compared with prior approaches that generate matrix triples
using PCGs for simpler correlations, MatNova achieves a
$10^6\times$ speedup and a $3\cdot10^5\times$ reduction in communication.
State-of-the-art systems for generating matrix triples use
non-PCG approaches, such as homomorphic encryption (HE).
Compared with the best GPU-based HE systems, MatNova achieves
a $17$--$43\times$ speedup and reduces communication
by $1541$--$8808\times$.
\end{abstract}
\section{Introduction}

Correlated randomness is a fundamental resource for efficient secure multi-party computation (MPC). Many state-of-the-art MPC protocols follow the \emph{preprocessing} paradigm, which separates computation into two phases: an input-independent \emph{offline} (or preprocessing) phase that generates correlated randomness, such as multiplication triples, and a fast \emph{online} phase in which the parties consume this randomness to compute the desired function securely.

The main challenge lies in generating this correlated
randomness efficiently.
Conventional preprocessing protocols based on oblivious transfer
(OT)~\cite{ips08,mascot,secureml,cryptflow2} and homomorphic encryption
(HE)~\cite{spdz,overdrive,gazelle,cheetah,bumblebee,bolt} require interaction between
the parties, with communication that grows linearly
with the number of correlations generated.
This communication is often substantially
larger than that of the online phase, making preprocessing
a significant contributor to the overall communication
cost of secure computation.

In the important two-party setting (2PC), pseudorandom correlation generators
(PCGs)~\cite{bcgi18,bcgikrs19} offer an alternative
that substantially reduces preprocessing communication.
The parties first interact to generate short correlated
seeds, with communication proportional to the seed size.
They subsequently expand these seeds locally,
without further interaction, into large batches
of correlated randomness.
Crucially, PCGs can achieve seed sizes that grow
sublinearly with the number of correlations generated,
substantially reducing preprocessing communication.
They also allow parties to store correlations compactly
as seeds and defer expansion until the correlations
are needed.

A rich line of work has made PCGs concretely efficient
for simple correlations, including oblivious transfers
(OTs)~\cite{bcgikrs19,eacodes,rrt23,blockacc26},
(vector) oblivious linear evaluations
(OLEs)~\cite{bcgi18,bcgikrs20,bccd23}, and scalar
multiplication triples~\cite{bcgikrs20,lxyy25field,lxyy25gr}.
These constructions have been extensively optimized
and now serve as building blocks for practical secure
computation~\cite{emp-toolkit,libote,ferret}. Beyond MPC, PCG-generated correlations have also found applications
in efficient zero-knowledge proofs~\cite{wolverine,quicksilver,macncheese}
and private set intersection~\cite{volepsi,rr22}.

While PCGs have become practical for simple correlations,
many 2PC applications benefit from more structured
correlations. In particular, matrix multiplication is central
to privacy-preserving machine learning~\cite{sigma,orca,secureml,piranha,crypten} and data analytics,
including tasks such as linear regression~\cite{gascon17},
matrix factorization~\cite{nikolaenko13}, and
clustering~\cite{mohassel20kmeans}.
A \emph{matrix multiplication triple}, or simply
\emph{matrix triple}, consists of additive shares of random
matrices $A,B,C\in\bbF^{k\times k}$ such that $C=AB$.
Matrix triples enable parties to securely multiply two
secret-shared $k\times k$ matrices with only $\bigO(k^2)$ online
communication, compared to $\bigO(k^3)$ when using
scalar triples~\cite{beaver91}.

Consider the problem of generating a batch of $N$ matrix triples over a field
$\bbF$, with computational security parameter
$\lambda$ and $\rho=\lceil\log_2|\bbF|\rceil$.
Several theoretical works have explored PCGs
for matrix triples
~\cite{bcgikrs20,lxyy25field}.
However, existing constructions suffer from three
limitations:

\begin{table*}[t]
\centering
\begin{tabular}{@{}lcccc@{}}
\toprule
\multirow[c]{2}{*}{Construction}
 & \multirow[c]{2}{*}{Seed size}
 & \multicolumn{2}{c}{Compute}
 & \multirow[c]{2}{*}{Minimum $N$} \\
\cmidrule(lr){3-4}
 & & PRG calls & $\bbF$ ops & \\
\midrule
Boyle et al.~\cite{bcgikrs20} &
$\bigO(\lambda^3\mmdim{}^2\log(N\mmdim))$ &
$\bigO(\lambda N\mmdim{}^3)$ &
$\bigO(N\mmdim{}^3\log(N\mmdim))$ &
$N > \lambda^3$ \\
Li et al.~\cite{lxyy25field} &
$\bigO(\lambda^3\mmdim{}\log(N\mmdim)+\lambda^2\mmdim{}^2\rho)$ &
$\bigO( N\mmdim{}^3\rho)$ &
$\bigO(N\mmdim{}^3\log\mmdim{}\log(N\mmdim))$ &
$N > \frac{\lambda^3}{k}$ \\
\textbf{\tool} &
$\bigO\!\left(\lambda^3\log\frac{N\mmdim{}^3}{r}\right)$ &
$\bigO\!\left(\frac{N\mmdim{}^3}{r}\right)$ &
$\bigO\!\left(\frac{N\mmdim{}^3}{r}\log\frac{N\mmdim{}^3}{r}\right)$ &
$N>\frac{\lambda^3}{k^2}$ \\
\bottomrule
\end{tabular}
\caption{Simplified cost of generating $N$ $\mmdim\times\mmdim$ triples over $\bbF$ (with regular noise optimization~\cite{bcgikrs20}  to all);  $\lambda$ is the computational security parameter, and $\rho=\lceil\log_2|\bbF|\rceil$. ``Minimum $N$'' gives an illustrative batch-size for 
stretch $>1$.}
\label{tab:matmul-pcg-compare-simple}
\end{table*}

\begin{enumerate}
\item \textbf{Large seed size.}
Boyle et al.~\cite{bcgikrs20} gave the first PCG
for matrix triples based on inner products with seed size
$\bigO(\lambda^3k^2\log(Nk))$ bits.
More recently, Li et al.~\cite{lxyy25field}
obtained a PCG for matrix triples with seed size
$\bigO(\lambda^3k\log(Nk)+\lambda^2k^2\rho)$ bits.
Thus, existing constructions have seed sizes that grow with $k^2$, resulting in substantial communication for seed generation in the 2PC setting.

\item \textbf{High expansion cost.}
All schemes incur substantial local computation measured in terms of PRG calls and field operations.
For example, the expansion in Boyle et al.~\cite{bcgikrs20} 
requires $\bigO(\lambda Nk^3)$ PRG calls and $\bigO(Nk^3\log(Nk))$
field operations; Li et al.'s field-operation bound~\cite{lxyy25field}
incurs an additional $\log k$ factor.
Hence, existing matrix-triple PCGs have only
been evaluated analytically or through extrapolated
cost estimates, leaving their end-to-end performance
and practicality unclear.

\item \textbf{High minimum workload.}
A PCG provides seed-size compression only when its
stretch---the ratio of expanded output size to seed
size---exceeds one.
Prior constructions require large batches to reach
this threshold.
For Li et al.~\cite{lxyy25field}, the stretch is
approximately $Nk/\lambda^3$, requiring
$N>\lambda^3/k$ under this estimate, or $N>4096$
for $\lambda=128$ and $k=512$.
Thus the construction is not viable for small-batch workloads,
such as individual secure-inference requests, unless
preprocessing is amortized across many requests, potentially requiring substantial storage for expanded triples.

\end{enumerate}

\subsection{Our contributions}
\label{sec:matmul-pcg-overview}
 We address all three limitations above and provide an asymptotically efficient and practical matrix-triple PCG which is secure under the \DSSD assumption~\cite{bgihn26pir} and offers the following features. In the following, $r$ is an assumption-dependent parameter that can be set to $64$.

\begin{enumerate}

\item \textbf{Small seed size.} Our PCG has seed size
$\bigO(\lambda^3\log(Nk^3/r))$ bits, improving upon prior constructions by at least a factor of $k$.

\item \textbf{Efficient expansion.}
Our expansion requires {$\bigO(Nk^3/r)$} PRG calls and 
$\bigO((Nk^3/r)\log(Nk^3/r))$ field operations.
We reduce PRG calls and field operations by factors of $r\lambda$ and $r$, respectively, relative to Boyle et al.~\cite{bcgikrs20}, and by $\rho r$ and $r\log k$ relative to Li et al.~\cite{lxyy25field}.

\item \textbf{Lower minimum workload.}
Compared to Li, et al~\cite{lxyy25field}, our construction requires much smaller batches to yield communication savings. We achieve a stretch of $\approx Nk^2/\lambda^3$. Concretely, when $k=512$, we require only $N>32$ for stretch greater than one as opposed to $N>4096$ required by Li et al.~\cite{lxyy25field}. 

\item\textbf{Extension to other correlations.} We extend our construction to two important classes of correlations: convolution triples, which are useful for secure convolutional neural network (CNN) inference~\cite{orca,piranha}, and authenticated matrix triples, which are needed for maliciously secure MPC~\cite{spdz}. Both extensions offer similar efficiency benefits.

\end{enumerate}
We provide an analytical comparison with prior works in Table~\ref{tab:matmul-pcg-compare-simple}.

\smallskip
\noindent\textbf{\tool.} 
To evaluate the practical efficiency of our constructions across different hardware platforms,
we develop end-to-end CPU and GPU implementations
of our PCGs encompassing both seed generation via 2PC and local expansion.
To reduce the computational cost of expansion,
we optimize the evaluation of Distributed Point Functions~\cite{bgi15} and polynomial
transforms, which constitute the two dominant computational bottlenecks.
We build \tool,  the first practical end-to-end PCG-based system for generating matrix and convolution triples.
Concretely, generating $2048$ matrix triples of dimension $512\times512$ takes less than $6$ seconds on a GPU and approximately $33$ seconds on a CPU, with only $20$~MB of communication. Our construction has a seed size of about $4.5$~MB per party, giving a stretch of about $1{,}400\times$.

\tool 
enables the first \emph{empirical}
comparison of PCG-based matrix triple generation against
state-of-the-art OT- and HE-based approaches.
Across our evaluated matrix-triple configurations,
\tool on the GPU is $17$--$43\times$ faster
than HE-based GPU baseline \Troy~\cite{pencil, troy}, while
requiring $1541$--$8808\times$ less communication. Even on the CPU, \tool is $13$--$19\times$
faster than the fastest CPU-based HE baseline, Rhombus~\cite{rhombus}, while requiring
$1386$--$5544\times$ less communication. 
Thus, \tool establishes PCG-based preprocessing as the
state-of-the-art approach for 2PC involving matrix products:
while its GPU implementation delivers the best performance,
even its CPU implementation outperforms the best prior alternative.

\section{Preliminaries}
\label{sec:prelim}

\noindent\textbf{Notation.}
Let $\secpar$ denote the computational security parameter and $\statpar$ the statistical security parameter. 
For integers
$a < b$, $[a,b)$ denotes $\{a,\dots,b-1\}$, and we abbreviate $[1,n]$ to $[n]$. Let $\bbZ$ denote the integers and $\bbZ_d$ the integers modulo $d$. Let $\bbF$ denote a finite field and $|\bbF|$ denote its size.
Vectors are in bold, while their elements use the same symbol in normal typeface with each element's index in subscript, e.g. $\arr \alpha=(\alpha_1, \alpha_2, \cdots)$. 
A vector is $t$-sparse if it has at most $t$ non-zero entries. 
The symbol $*$ denotes element-wise vector multiplication. {For a matrix $A$, we write $A[i,j]$ for its entry
in row $i$ and column $j$.} We write $x\sample S$ for a uniform sample from the set $S$, and
$\indist$ for computational indistinguishability. 

Protocols are run by two parties $P_0$ and $P_1$. Unless stated otherwise, we consider computational security
against a static, semi-honest adversary corrupting at most
one of the two parties.
\\

\noindent\textbf{Secret Sharing Schemes~\cite{blakley79, shamir79}.} 
For $x\in\bbF$, an additive sharing
$\ashare{x}=(\ashare{x}_0,\ashare{x}_1)$
samples uniformly random
$\ashare{x}_0,\ashare{x}_1\in\bbF$ such that
$\ashare{x}_0+\ashare{x}_1=x$ and party $P_b$
holds $\ashare{x}_b$.
For $x\in\bin^\ell$, a XOR sharing
$\xshare{x}=(\xshare{x}_0,\xshare{x}_1)$
samples uniformly random
$\xshare{x}_0,\xshare{x}_1\in\bin^\ell$ such that
$\xshare{x}_0\oplus\xshare{x}_1=x$.
For malicious security, we use SPDZ-style authenticated
sharing~\cite{spdz} as follows: Let $\Delta\in\bbF$ be a
global MAC key shared additively between the parties.
An authenticated sharing of $x\in\bbF$ is denoted
$\aushare{x}=(\ashare{x},\ashare{\Delta \cdot x})$.
These sharing schemes extend naturally to vectors and matrices by operating on each element independently.

\noindent\textbf{Triples~\cite{beaver91}.} A multiplication triple (alternatively, a \emph{scalar} triple) over
$\bbF$ consists of additive shares of uniformly random $a,b\in\bbF$
and $c=ab$. An inner product triple of length-$k$ consists of shares of random $\arr u, \arr v \in \bbF^k$ and $c=\langle \arr u, \arr v \rangle$. A matrix triple
over $\bbF$ similarly consists of additive shares of random matrices $A,B$ and their
product $C=AB$. An AND triple consists of XOR shares of uniformly random
$a,b\in \bin$ and $c=a\land b$.
\\

\noindent \textbf{Polynomial rings.} Our construction uses the polynomial ring
$
\ringR =
\bbF[X_1,\ldots,X_m]/
(X_1^{d}-1,\ldots,X_m^{d}-1)
$, where $d \mid |\bbF|-1$. Let $\ringsize=d^m$ denote the number of monomials.
For $\arr\alpha=(\alpha_1,\ldots,\alpha_m)\in \bbZ_d^m$, we write
$X^{\arr\alpha}$ to denote the monomial $\prod_{j=1}^m X_j^{\alpha_j}$.
Thus, a polynomial $f\in\ringR$ can be written as $f=\sum_{\arr\alpha\in \bbZ_d^m}f_{\arr\alpha} X^{\arr\alpha}$ for coefficients $f_{\arr\alpha}\in\bbF$. We will sometimes identify a polynomial in $\ringR$ with its coefficient vector in $\bbF^\ringsize$.
A polynomial is \emph{$t$-sparse} if at most $t$ of its coefficients are
non-zero. A polynomial can be secret shared by secret sharing its coefficients.
Let $\Omega$ denote the set of the $d$-th roots of unity in $\bbF$. The Chinese Remainder Theorem (CRT) gives a ring isomorphism
$\phimap:\ringR\to\bbF^{\ringsize}$, where, for $f \in \ringR$, $\phimap(f)=(f(\arr\omega))_{\arr\omega \in \Omega^m}$. The map $\phimap$ can be computed via the Fast Fourier Transform using $\bigO(M\log M)$ field operations~\cite{oberst07fft}. 
{Let $\arr f=(f_1, \cdots, f_r) \in \ringR^r$ and $\arr g = (g_1, \cdots, g_r) \in \ringR^r$ where
$f_i,g_i\in\ringR$ for $i\in[r]$, and let
$h=\langle\arr f,\arr g\rangle$. Then it holds that
\[
\sum_{i=1}^{r}\phimap(f_i)*\phimap(g_i)=\phimap(h),
\]
where $*$ denotes element-wise multiplication and addition is also element-wise.}
In implementation, ring multiplications happen using $\phimap$ on both operands and produces output in $\bbF^M$. Looking ahead, since final step of all constructions apply $\phimap$ to produce field outputs, $\phimap^{-1}$ is not required.

\subsection{Pseudorandom Correlation Generators}
\label{sec:prelim-pcg}
A pseudorandom correlation generator (PCG)~\cite{bcgi18,bcgikrs19}
generates short seeds that parties can locally expand into long,
correlated pseudorandom outputs. We formalize this notion below.

\begin{definition}[Reverse-sampleable correlation generator~\cite{bcgikrs19}]
A \emph{correlation generator} is a PPT algorithm
$\mathcal{C}(1^\secpar)$ that outputs a pair of
$poly(\lambda)$-length strings $(R_0,R_1)$. Party $P_b$ gets $R_b$.
It is \emph{reverse-sampleable} if there exists a PPT
algorithm $\mathsf{RSample}$ that, given $R_b$, can sample
$R_{1-b}$ such that the resulting joint distribution is
computationally indistinguishable from $\mathcal{C}(1^\secpar)$.
\end{definition}

Examples of reverse-sampleable correlations include random
oblivious transfer (OT)\footnote{In random OT, the sender  gets two random $\ell$-bit messages
$x_0,x_1\in\bin^\ell$, while the receiver  gets
a random bit $b\in\bin$ and $x_b$.}, oblivious linear evaluation (OLE)\footnote
{In random OLE, party $P_b$ gets  $x_b\sample\bbF$ and $\ashare{x_0x_1}_b$.}, multiplication, inner product, and matrix multiplication
triples, and their authenticated versions~\cite{bcgikrs19}.

\begin{definition}[Pseudorandom correlation generator~\cite{bcgikrs20}]
\label{def:pcg}
Let $\correlation$ be a reverse-sampleable correlation generator. A \PCG\ for
$\correlation$ is a pair of PPT algorithms $(\PCG.\Gen,\PCG.\Expand)$ such that
\begin{itemize}[leftmargin=1.5em,itemsep=1pt,topsep=2pt]
  \item $\PCG.\Gen(1^\secpar)$ outputs a pair of seeds
        $(k_0,k_1)$
  \item $\PCG.\Expand(b,k_b)$, given a party
        index $b\in\bin$ and a seed $k_b$, outputs a string $R_b\in\bin^{\ell}$.
\end{itemize}
The algorithms $(\PCG.\Gen, \PCG.\Expand)$ should satisfy:
\begin{itemize}[leftmargin=1.5em,itemsep=2pt,topsep=2pt]
  \item \textbf{Correctness.} \\
  $\correlation(1^\secpar) \indist\ \{(R_0,R_1):(k_0, k_1) \leftarrow \PCG.\Gen(1^\secpar);R_b\gets\PCG.\Expand(b,k_b)\text{ for }b\in\bin\}$
  
  \item \textbf{Security.} Let $\RSample$ be the reverse-sampling
        algorithm for $\mathcal C$. For each $b\in\bin$,
        the following distributions are computationally
        indistinguishable:
        \[
        \begin{aligned}
        \mathsf{Real}_b=\big\{&(k_{1-b},R_b): (k_0,k_1)\gets\PCG.\Gen(1^\secpar),\\
&R_b\gets\PCG.\Expand(b,k_b)\big\},
        \end{aligned}
        \]
        \[
        \begin{aligned}
        \mathsf{Ideal}_b=\big\{&(k_{1-b},R_b):(k_0,k_1)\gets\PCG.\Gen(1^\secpar),\\
          &R_{1-b}\gets\PCG.\Expand(1-b,k_{1-b}),\\
          &R_b\gets\RSample(1-b,R_{1-b})\big\}.
        \end{aligned}
        \]
\end{itemize}
\end{definition}

A trivial construction simply has $\PCG.\Gen$ output a sample from $\mathcal C$. We only focus on non-trivial constructions where the seed size (i.e., size of $k_0$ and $k_1$) is 
substantially smaller than the samples from $\mathcal{C}$.

\subsection{Computational Hardness Assumptions}
\label{sec:prelim-assump}
\label{sec:prelim-dssd}

Our constructions rely on the Doubly Stationary Syndrome Decoding (DSSD) assumption of Boyle et al.~\cite{bgihn26pir}, specialized to quasi-abelian codes, a setting also considered in their work. We denote this specialization by QA-DSSD. \\

\noindent\textbf{Public Parameters.} Let $\ringR$ be the polynomial ring defined above with $\ringsize=d^m$ coefficients. 
For $c\ge 1$, let $\Adist{\ringR}{c}$ denote the distribution
over $\ringR^c$ obtained by uniformly sampling
$\arr a'\sample\ringR^{c-1}$ and setting
$\arr a=(\arr a',1)$. For $1\le r\le q$, let
$\AprimeDist{\ringR}{c}{q}{r}$ denote the distribution over
$(\ringR^c)^q$ obtained by independently sampling
$\lceil q/r\rceil$ vectors from $\Adist{\ringR}{c}$ and repeating
each vector $r$ times, except possibly the last. For example, when $q=7$ and $r=3$, we independently sample $\arr a_1,\arr a_2,\arr a_3\sample\Adist{\ringR}{c}$ and output
$
(\arr a_1,\arr a_1,\arr a_1,
\arr a_2,\arr a_2,\arr a_2,\arr a_3).
$

\noindent\textbf{Noise Distributions.}
Let $\arr s \in \bin^\ringsize$ be a $t$-sparse boolean vector. Consider the following two distributions:
\begin{itemize}[leftmargin=1.5em,itemsep=1pt,topsep=2pt]
\item \emph{Uniform} ($\Lunif$):
Sample $\arr s$ uniformly from the set of all vectors in $\bin^M$
with exactly $t$ non-zero elements.
\item \emph{Regular} ($\Lreg$): Let $t\mid \ringsize$ and partition $\arr s$ into $t$ consecutive blocks of length $\frac{\ringsize}{t}$
and independently and uniformly choose one non-zero element
per block. For $\ringsize=12, t=3$, $\arr s$ may look like
$
(\underbrace{0010}_{4}\mid
\underbrace{0100}_{4}\mid\underbrace{0001}_{4})
$.

\end{itemize}

For $\mathcal L\in\{\Lunif,\Lreg\}$, define
$\Ldist{\ringR}{t}{q}$ as the following distribution over
$\ringR^q$. Sample a $t$-sparse boolean vector
$\arr s\sample\mathcal L$ and independently sample
$\arr u^{(1)},\ldots,\arr u^{(q)}\sample\bbF^\ringsize$. For each $i\in[q]$, let
$f^{(i)}\in\ringR$ be the $t$-sparse polynomial whose coefficient
vector is $\arr s * \arr u^{(i)}$.
The output of $\Ldist{\ringR}{t}{q}$ is
$\arr f = (f^{(1)},\ldots,f^{(q)})$. We call $\arr s$ the \emph{support} of the polynomial vector $\arr f$. All the polynomials in $\arr f$ share the same support.

\begin{definition}[Decisional \DSSD~\cite{bgihn26pir}]
\label{def:dssd}
Let $\ringR,c,t,q,r,\mathcal L$ be as defined above.
Sample 
$(\arr a^{(i)})_{i\in[q]}\sample\AprimeDist{\ringR}{c}{q}{r}$.
Let $E\in\ringR^{q\times c}$ be a noise matrix
whose columns are sampled from
$\Ldist{\ringR}{t}{q}$ and thus the polynomials in a column have the same support. Let $\arr e^{(i)}$ denote
its $i$-th row. 
The decisional $\DSSD(\ringR,c,t,q,r,\mathcal L)$
assumption states that
\[
\left(
\arr a^{(i)},
\langle\arr a^{(i)},\arr e^{(i)}\rangle
\right)_{i\in[q]}
\indist
\left(\arr a^{(i)},
u^{(i)}
\right)_{i\in[q]}, \text{where } u^{(i)} \sample \ringR
\]
for suitable choice of parameters (Section~\ref{sec:evaluation}).
\end{definition}

\noindent\textbf{Terminology.} In the context of the assumption, $c$ is called the compression factor, $t$ is called the noise weight and $r$ is the reuse parameter that reflects the number of times a public parameter $\arr a \in \ringR^c$ is reused. 

\subsection{Building Block: Function Secret Sharing}
\label{sec:prelim-fss}

Function secret sharing (\FSS)~\cite{bgi15,bgi16} allows succinct sharing of 
functions between two parties.

\begin{definition}[Function Secret Sharing~\cite{bcgikrs20}]
Let $\mathcal F$ be a class of functions
$f:\mathcal I\to G$, where $\mathcal I$ is the input
domain and $(G,+)$ is an abelian group.
A 2-party \FSS scheme
for $\mathcal F$ consists of two PPT algorithms
$(\FSS.\Gen,\FSS.\Eval)$ such that
\begin{itemize}[leftmargin=1.5em,itemsep=1pt,topsep=2pt]
    \item $\FSS.\Gen(1^\secpar,f)$ outputs
    a pair of keys $(K_0,K_1)$. We assume that
    the keys specify $\mathcal I$ and $G$.

    \item $\FSS.\Eval(b,K_b,x)$, given a party index $b\in\bin$,
    a key $K_b$, and an input $x\in\mathcal I$,
    outputs an element $y_b\in G$.
\end{itemize}

The scheme should satisfy the following:
\begin{itemize}[leftmargin=1.5em,itemsep=2pt,topsep=2pt]
    \item \textbf{Correctness.}
    For every $f\in\mathcal F$ and $x\in\mathcal I$,  
    \[
    \Pr\left[
    \begin{gathered}
    \sum_{b\in\bin}\FSS.\Eval(b,K_b,x)=f(x):\\
    (K_0,K_1)\gets\FSS.\Gen(1^\secpar,f)
    \end{gathered}
    \right]=1.
    \]

    \item \textbf{Security.} Let $\mathsf{Leak}\bin^* \rightarrow \bin^*$ be a function specifying the allowed leakage about $f \in \mathcal F$.
    Then for $b\in\bin$, there exists a PPT
    simulator $\mathsf{Sim}_b$ such that for every
    polynomial-size sequence of functions
    $f_\secpar\in\mathcal F$, the 
    distributions
    $
    \left\{
    K_b:
    (K_0,K_1)\gets
    \FSS.\Gen(1^\secpar,f_\secpar)
    \right\}
    $
    and
    $
    \left\{
    K_b\gets
    \mathsf{Sim}_b(1^\secpar,
    \mathsf{Leak}(f_\secpar))
    \right\}
    $ are computationally indistinguishable. For us,  $\mathsf{Leak}(f_\secpar)$ is always $(\mathcal{I}, G)$.
\end{itemize}
\end{definition}
The keys $(K_0, K_1)$ are called {\em FSS keys} and their size is referred to as {\em keysize}. Let $\FSS.\FullEval(b, K_b)$ denote the algorithm that returns $\FSS.\Eval(b, K_b, x)$ for all $x \in \mathcal{I}$. For the constructions we use, $\FSS.\FullEval$ is significantly cheaper than running $\FSS.\Eval(b, K_b, x)$ for each $x \in \mathcal I$. 
We use $\FSS$ schemes for following two classes of functions. \\

\noindent\textbf{Point functions.} For
$\alpha\in \bbZ_N, \beta \in G$, the point function
$f_{\alpha,\beta}:\bbZ_N \to G$ outputs $\beta$ at
$\alpha$ and $0\in G$ elsewhere. An \FSS\ scheme
for point functions is a Distributed Point
Function (\DPF)~\cite{gi14,bgi15}. Let $\ell_G=\lceil\log_2|G|\rceil$ and $\PRG:\{0,1\}^{\lambda}\to\{0,1\}^{2\lambda+2}$ be a length doubling pseudorandom generator. The optimized \DPF construction in Boyle et al.~\cite{bgi16} has a keysize of at most $\lceil\log_2 N\rceil(\lambda+2)+\lambda+\ell_G$ bits and \FullEval\ requires at most
$N(1+\lceil\ell_G/(\lambda+2)\rceil)$ \PRG calls.  \\

\noindent\textbf{Sum of point functions.} For tuples
$\arr\alpha=(\alpha_1,\ldots,\alpha_t)\in\bbZ_N^t$
and $\arr\beta=(\beta_1,\ldots,\beta_t)\in G^t$, the sum of point functions is
$
f_{\arr\alpha,\arr\beta}(x)
=\sum_{i=1}^{t}f_{\alpha_i,\beta_i}(x)
$, where $f_{\alpha_i,\beta_i}$ is a point function as defined above.
 An \FSS\ scheme for the sum of $t$ point functions is denoted by \emph{$t$-\SPFSS}~\cite{bcgikrs19}.
We consider two constructions.
The first, $\SPFSS_{\DPF}$, invokes a \DPF\ once for each
point function and sums the resulting evaluation shares.
Hence, its cost is $t$ times the cost of a \DPF.
The second, $\SPFSS_{\mathrm{hash}}$, is the specialized
construction of Agarwal et al.~\cite{arr2294dmpf}.
It has the same asymptotic key size but requires only 
$2N(1+\lceil\ell_G/(\lambda+2)\rceil)$ \PRG calls.
\\

\noindent{\textbf{Sharing sparse polynomials with FSS.}}
For $t\geq 1$, consider a $t$-sparse polynomial $f=\sum_{\arr\alpha\in A} f_{\arr\alpha} X^{\arr\alpha} \in\ringR$ 
where $A \subseteq \bbZ_d^m$ is the set of non-zero positions (or support) of $f$ and $|A|\leq t$. 
Note that the polynomial $f$ can be secret shared using 
 $t$-\SPFSS  with domain $\bbZ_d^m$ and range $\bbF$ that sums the point functions corresponding to the non-zero positions $\arr\alpha$ in $A$ and whose outputs are their corresponding coefficients $f_{\arr\alpha}$.
 Similarly, a vector of polynomials
$\arr f=(f^{(i)})_{i\in[r]}\in\ringR^r$
sharing a common support $A$ can be shared using one
$t$-\SPFSS\ instance with outputs in $\bbF^r$.
We denote these sharings using $\SPFSS.\Gen(1^\lambda,f)$ and
$\SPFSS.\Gen(1^\lambda,\arr f)$.

\section{PCG for Inner Product and Matrix Triples}
\label{sec:matmul-pcg}

We start by constructing a PCG for inner-product triples (\cref{sec:ip-pcg}), and
then build on those ideas to construct efficient PCGs for matrix triples,
(\cref{sec:mm-pcg}), convolution triples (\cref{sec:conv-pcg}) and their authenticated versions (\cref{sec:auth-pcg}).
For ease of exposition, we first describe our schemes assuming the PCG's \Gen\ algorithm is executed by a trusted dealer and then discuss how the dealer can be replaced by an efficient two-party protocol in Section~\ref{sec:mm-distributed-gen}.

\subsection{PCG for Inner-Product Triples}
\label{sec:ip-pcg} 
A length-$\ipdim$ inner-product triple consists of additive
shares of independently uniform vectors
$\arr u,\arr v\in\bbF^{\ipdim}$ and their inner product
$w=\langle\arr u,\arr v\rangle$.
For $\ipdim=1$, this is a (scalar) multiplication triple.
We denote $N$ such length-$\ipdim$ triples by
$\iptrip{N}{\ipdim}$ and construct a PCG for this correlation. \\

\noindent\textbf{Warm-up construction from existing PCGs.}
Let $\trip{N\ipdim}$ denote $N\ipdim$ scalar multiplication
triples.
These yield $N$ length-$\ipdim$ inner-product triples locally:
partition them into $N$ groups of $\ipdim$, concatenate the
input shares within each group, and sum the product shares.
Applying this reduction to existing scalar-triple
PCGs~\cite{bcgikrs20,bccd23} gives a PCG for
$\iptrip{N}{\ipdim}$ with seed size
$\bigO(\lambda^3\log(N\ipdim))$ bits and expansion cost
$\bigO(\lambda^2N\ipdim)$ PRG calls and
$\omega(N\ipdim\log(N\ipdim))$ field operations\footnote{Boyle et al.~\cite{bcgikrs20}
also construct a PCG for inner-product OLEs directly from
ring OLEs.
Pairing these yields inner-product triples with the same
asymptotic seed size and PRG cost as the scalar-triple
baseline.}.
Our direct construction below reduces this expansion cost. \\

\noindent\textbf{Our Direct construction.}
Let $d,m,M,c,t,q,r$ be as in \cref{sec:prelim}, with
$q=r>1$ and $r\mid\ipdim$, and choose $\ringR$ with
$M=N\ipdim/r$.
Let $\Adist{\ringR}{c}$ and $\Ldist{\ringR}{t}{r}$ be the
corresponding public-parameter and noise distributions.
We first construct a PCG for a length-$r$ inner-product
triple over $\ringR$, consisting of additive shares of
independently uniform $\arr f,\arr g\in\ringR^r$ and
$h=\langle\arr f,\arr g\rangle$.
Denote this correlation by $\iptripR{\ringR}{r}$.
We then use the CRT isomorphism to {\em locally} convert this
ring-level triple $\iptripR{\ringR}{r}$ into $\iptrip{N}{k}$ over $\bbF$.

Let $\arr a\sample\Adist{\ringR}{c}$ be the public parameter
vector in $\ringR^c$.
The dealer samples
$\arr s_i,\arr e_i\sample\Ldist{\ringR}{t}{r}$
independently for each $i\in[c]$,
and forms the sparse noise matrices
\[
S=(\arr s_1\ \cdots\ \arr s_c),
\qquad
E=(\arr e_1\ \cdots\ \arr e_c)
\in\ringR^{r\times c}.
\]
Define $\arr f=S\arr a\in\ringR^r$ and
$\arr g=E\arr a\in\ringR^r$.
Under the \DSSD\ assumption, $\arr f$ and $\arr g$ are
jointly pseudorandom given $\arr a$ and serve as the inputs
to the ring-level triple.

Since $\arr a$ is public, sharing $\arr f$ and $\arr g$
reduces to sharing $S$ and $E$.
The polynomials within each column share a support of size
at most $t$, so each column can be shared using one
$t$-\SPFSS\ instance with domain $\bbZ_d^m$ and range
$\bbF^r$.
The dealer therefore invokes
$t\text{-}\SPFSS.\Gen(1^\lambda,\arr s_i)$ and
$t\text{-}\SPFSS.\Gen(1^\lambda,\arr e_i)$ for each $i\in[c]$,
using $2c$ instances in total.
After expanding its keys, each party $P_b$ locally computes
\[
\ashare{\arr f}_b=\ashare{S}_b\arr a,
\qquad
\ashare{\arr g}_b=\ashare{E}_b\arr a.
\]

It remains to share
\[
h=\langle\arr f,\arr g\rangle
=\arr a^\top S^\top E\arr a\in\ringR.
\]
Since $\arr a$ is public, it suffices to share the $c^2$
entries of $S^\top E$.
We show that each entry is at most $t^2$-sparse.

Fix columns $\arr\colS=(s_1^{*},\ldots,s_r^{*})$ of $S$
and $\arr\colE=(e_1^{*},\ldots,e_r^{*})$ of $E$.
Their corresponding entry is
$\langle\arr\colS,\arr\colE\rangle
=\sum_{i=1}^{r}s_i^{*}e_i^{*}$.
By the definition of $\Ldist{\ringR}{t}{r}$, there exist
sets $A,B\subseteq\bbZ_d^m$, with $|A|,|B|\leq t$,
that contain the supports of all polynomials in
$\arr\colS$ and $\arr\colE$, respectively.
For each $i\in[r]$,
\[
s_i^{*}=\sum_{\arr\alpha\in A}
a_{i,\arr\alpha}X^{\arr\alpha},
\qquad
e_i^{*}=\sum_{\arr\beta\in B}
b_{i,\arr\beta}X^{\arr\beta},
\]
and define the coefficient vectors
\[
\arr a_{\arr\alpha}
=(a_{1,\arr\alpha},\ldots,a_{r,\arr\alpha}),
\qquad
\arr b_{\arr\beta}
=(b_{1,\arr\beta},\ldots,b_{r,\arr\beta}).
\]
Then
\[
\begin{aligned}
\langle\arr\colS,\arr\colE\rangle
&=\sum_{i=1}^{r}
\left(\sum_{\arr\alpha\in A}
a_{i,\arr\alpha}X^{\arr\alpha}\right)
\left(\sum_{\arr\beta\in B}
b_{i,\arr\beta}X^{\arr\beta}\right)\\
&=\sum_{\arr\alpha\in A}\sum_{\arr\beta\in B}
\left(\sum_{i=1}^{r}
a_{i,\arr\alpha}b_{i,\arr\beta}\right)
X^{\arr\alpha+\arr\beta}\\
&=\sum_{\arr\alpha\in A}\sum_{\arr\beta\in B}
\langle\arr a_{\arr\alpha},\arr b_{\arr\beta}\rangle
X^{\arr\alpha+\arr\beta},
\end{aligned}
\]
where exponent addition is componentwise modulo $d$.
Thus, the support is contained in
$A+B=\{\arr\alpha+\arr\beta:
\arr\alpha\in A,\arr\beta\in B\}$,
whose size is at most $|A||B|\leq t^2$.
Thus, each entry of $S^\top E$ can be shared using a
single $t^2$-\SPFSS\ instance with domain $\bbZ_d^m$
and range $\bbF$.
For each $i,j\in[c]$, the dealer invokes
$t^2\text{-}\SPFSS.\Gen(1^\lambda,\langle\arr s_i,\arr e_j\rangle)$.
After expanding its keys to obtain shares of $S^\top E$,
$P_b$ locally computes
\[
\ashare{h}_b=\arr a^\top\ashare{S^\top E}_b\arr a,
\]
completing the construction for $\iptripR{\ringR}{r}$. \\

\noindent\emph{From ring triples to field triples.}
We use the CRT isomorphism
$\phimap:\ringR\to\bbF^M$ from \cref{sec:prelim}
to locally convert $\iptripR{\ringR}{r}$ into
$\iptrip{M}{r}$.
Since $h=\langle\arr f,\arr g\rangle$,
\[
\phimap(h)=\sum_{i=1}^{r}\phimap(f_i)*\phimap(g_i).
\]
For each $j\in[M]$, define
\[
\arr u_j=(\phimap(f_i)_j)_{i\in[r]},
\qquad
\arr v_j=(\phimap(g_i)_j)_{i\in[r]},
\qquad
w_j=\phimap(h)_j.
\]
Then $w_j=\langle\arr u_j,\arr v_j\rangle$.
By the linearity of $\phimap$, each party obtains its shares
of these triples by applying $\phimap$ componentwise to its
shares of $\arr f$ and $\arr g$, and to its share of $h$.
For the ideal correlation, the CRT bijection maps the
independently uniform ring inputs to independent uniform
field coordinates.
Hence, the pairs $(\arr u_j,\arr v_j)$ are independent
across $j$, yielding $M$ independent inner-product triples.
Finally, since $M=N\ipdim/r$, we partition these triples
into $N$ groups of $\ipdim/r$ triples each.
Within each group, the parties locally concatenate their
input-vector shares and sum their inner-product shares,
yielding $\iptrip{N}{\ipdim}$. \\

\noindent\textbf{Formal Description.} Although described over $\ringR$, the construction performs
ring arithmetic in the evaluation representation.
We apply $\phimap$ entrywise to the expanded shares of
$S$, $E$, and $Q=S^\top E$, and use precomputed evaluations
of the public parameter vector $\arr a$.
Coordinatewise computation then produces the field-level
triple shares directly, without inverse transforms.
We provide formal construction in \cref{fig:ip-pcg}, where a tilde denotes the evaluation
representation, and the superscript $(j)$ selects the
$j$-th coordinate of each entry.

\newcommand{\inpK}{L}
\newcommand{\prodK}{K}

\begin{figure}[!t]
\begin{mdframed}
\begin{center}
\textbf{Construction $\ippcg{N}{\ipdim}$}
\end{center}
\textbf{Parameters:}
Let $m,d,\ringR,M,c,t,q,r,\Adist{\ringR}{c}$ and
$\Ldist{\ringR}{t}{r}$ be as in \cref{sec:prelim},
with $q=r>1$, $r\mid\ipdim$, and $M=N\ipdim/r$.
Let $(\SPFSS.\Gen,\SPFSS.\FullEval)$ be a sum-of-point-functions
FSS scheme over $\bbZ_d^m$, supporting ranges $\bbF^r$
and $\bbF$.\\
\textbf{Public parameters:}
Sample $\arr a\sample\Adist{\ringR}{c}$ and precompute
$\widetilde{\arr a}=\phimap(\arr a)\in(\bbF^M)^c$,
applying $\phimap$ entrywise.\\
\textbf{Output:} $\iptrip{N}{\ipdim}$.
\medskip

\noindent\textbf{$\Gen(1^\secpar)$:}
\begin{enumerate}[leftmargin=1.5em,itemsep=1pt,topsep=2pt]
\item For all $i\in[c]$, sample
$\arr s_i,\arr e_i\sample\Ldist{\ringR}{t}{r}$.
Set
$S=(\arr s_1\ \cdots\ \arr s_c)$,
$E=(\arr e_1\ \cdots\ \arr e_c)$,
and $Q=S^\top E$.

\item For each $i\in[c]$, generate {\em input keys}
\[
\begin{aligned}
(\inpK^i_0,\inpK^i_1)
&\gets t\text{-}\SPFSS.\Gen(1^\secpar,\arr s_i),\\
(\inpK^{c+i}_0,\inpK^{c+i}_1)
&\gets t\text{-}\SPFSS.\Gen(1^\secpar,\arr e_i).
\end{aligned}
\]
For each $(i,j)\in[c]^2$, generate {\em cross-term keys}
\[
(\prodK^{i,j}_0,\prodK^{i,j}_1)
\gets t^2\text{-}\SPFSS.\Gen(1^\secpar,Q[i,j]).
\]

\item Output
$k_b=((\inpK^i_b)_{i\in[2c]},
(K^{i,j}_b)_{(i,j)\in[c]^2})$ to $P_b$ for $b \in \bin$.
\end{enumerate}
\medskip

\noindent\textbf{$\Expand(b,k_b)$:}
\begin{enumerate}[leftmargin=1.5em,itemsep=1pt,topsep=2pt]
\item Expand the input keys to obtain
$\ashare{S}_b,\ashare{E}_b\in\ringR^{r\times c}$,
whose columns are
\[
\begin{aligned}
\ashare{\arr s_i}_b
&=t\text{-}\SPFSS.\FullEval(b,\inpK_b^i),\\
\ashare{\arr e_i}_b
&=t\text{-}\SPFSS.\FullEval(b,\inpK_b^{c+i}),
\end{aligned}
\qquad i\in[c].
\]
View the outputs as coefficient representations of the shared polynomials.

\item Expand cross-term keys to obtain
$\ashare{Q}_b\in\ringR^{c\times c}$ s.t.
\[
\ashare{Q[i,j]}_b
=t^2\text{-}\SPFSS.\FullEval(b,\prodK_b^{i,j})
\]
for each $(i,j)\in[c]^2$, again interpreting the outputs
as coefficient representation.

\item Apply $\phimap$ entrywise to compute
\[
\widetilde S_b=\phimap(\ashare{S}_b),
\quad
\widetilde E_b=\phimap(\ashare{E}_b),
\quad
\widetilde Q_b=\phimap(\ashare{Q}_b).
\]

\item For each $j\in[M]$, compute over $\bbF$:
\[
\begin{aligned}
\ashare{\arr u_j}_b
=\widetilde S_b^{(j)}&\widetilde{\arr a}^{(j)},\qquad
\ashare{\arr v_j}_b
=\widetilde E_b^{(j)}\widetilde{\arr a}^{(j)},\\
\ashare{w_j}_b
&=(\widetilde{\arr a}^{(j)})^\top
  \widetilde Q_b^{(j)}\widetilde{\arr a}^{(j)}.
\end{aligned}
\]

\item Partition $[M]$ into $N$ consecutive groups of
$\ipdim/r$ indices each.
Within each group, concatenate the input-vector shares
and sum the inner-product shares to obtain one
length-$\ipdim$ inner-product triple.
Output the resulting $N$ triples.
\end{enumerate}
\end{mdframed}
\caption{PCG construction for
inner-product triples over $\bbF$.}
\label{fig:ip-pcg}
\end{figure}

The following theorem establishes security for any sparse
noise distribution $\mathcal L$ satisfying the stated
assumption and gives per-party costs for \Lunif\ and
\SPFSSdpf, as in prior work~\cite{bcgikrs20,lxyy25field}.
The costs exclude public-parameter preprocessing.

\begin{theorem}[PCG for $\iptrip{N}{\ipdim}$]
\label{thm:ip-pcg}
Let the parameters be as in \cref{fig:ip-pcg}, with
$M=N\ipdim/r$ and $r\mid\ipdim$.
Assuming $\DSSD(\ringR,c,t,r,r,\mathcal L)$ and secure
$\SPFSS$, $\ippcg{N}{\ipdim}$ is a secure PCG for
$\iptrip{N}{\ipdim}$.
Let $\rho=\lceil\log_2|\bbF|\rceil$ and
$\rho_j=1+\lceil j\rho/(\lambda+2)\rceil$.
Then:
\begin{itemize}[leftmargin=1.5em,itemsep=1pt,topsep=2pt]
  \item Seed size is at most
  $2ct((\lambda+2)\lceil\log_2M\rceil+\lambda+r\rho)
  +c^2t^2((\lambda+2)\lceil\log_2M\rceil+\lambda+\rho)$ bits.

  \item $\Expand$ makes at most
  $(2ct\rho_r+c^2t^2\rho_1)M$ \PRG\ calls.

  \item $\Expand$ makes $c^2+2cr$ calls to
  $\phimap$ and at most
  $(3c^2t^2+6ctr+2c^2+4cr)M$ additional field operations,
  totaling $\bigO((c^2t^2+ctr)M+(c^2+cr)M\log M)$
  operations in $\bbF$.
\end{itemize}
\end{theorem}

\begin{proof}
It suffices to prove correctness and security for the
ring-level correlation $\iptripR{\ringR}{r}$, since the
local conversion in \cref{sec:ip-pcg} preserves both
properties and yields $\iptrip{N}{\ipdim}$.

\noindent\emph{Correctness.}
Since $S$ and $E$ are sampled independently, two applications
of \DSSD\ give
$(\arr a,\arr f,\arr g)
\indist(\arr a,\arr f',\arr g)
\indist(\arr a,\arr f',\arr g')$,
where $\arr f',\arr g'\sample\ringR^r$ are independently
uniform.
By $\SPFSS$ correctness and security, the parties obtain
additive shares of $S,E,S^\top E$ (that individually hide
these matrices), 
and hence of $\arr f$, $\arr g$, and
$h=\langle\arr f,\arr g\rangle$.

\smallskip
\noindent\emph{PCG security.}
Fix a corrupted party $P_b$ with seed $k_b$.
By $\SPFSS$ correctness, the other party's shares are
$(\arr f-\ashare{\arr f}_b,
\arr g-\ashare{\arr g}_b,
\langle\arr f,\arr g\rangle-\ashare{h}_b)$.
Since $P_b$'s shares are determined by $(\arr a,k_b)$,
PCG security in \cref{def:pcg} follows if
$(\arr a,k_b,\arr f,\arr g)
\indist(\arr a,k_b,\arr f',\arr g')$,
where $\arr f',\arr g'\sample\ringR^r$ are independently
uniform and independent of $(\arr a,k_b)$.

{\em Hybrid Argument.} First, replace the \SPFSS\ keys in $k_b$ with independently
simulated keys, and denote the resulting seed by $\hat{k}_b$.
The simulators use only the public domains, ranges, and
fixed sparsity bounds.
By $\SPFSS$ security,
$(\arr a,k_b,\arr f,\arr g)
\indist(\arr a,\hat{k}_b,\arr f,\arr g)$.

Second, the simulated seed $\hat{k}_b$
is independent of $\arr a, S,E$ and hence of $\arr f,\arr g$.
Two applications of \DSSD\ therefore give
$(\arr a,\hat{k}_b,\arr f,\arr g)
\indist(\arr a,\hat{k}_b,\arr f',\arr g')$.

Finally, restore the real keys using $\SPFSS$ security
to obtain
$(\arr a,\hat{k}_b,\arr f',\arr g')
\indist(\arr a,k_b,\arr f',\arr g')$.

\end{proof}

\noindent\textbf{Cost comparison with the warm-up construction.}
Instantiated with the $\mathsf{QA\text{-}SD}$-based
scalar-triple PCG~\cite{bccd23}, \Lunif, and \SPFSSdpf,
the warm-up construction has seed size at least
$c^2t^2\lambda\log(N\ipdim)$ bits and expansion cost
$2c^2t^2N\ipdim$ \PRG\ calls and
$\bigO(c^2N\ipdim(t^2+\log(N\ipdim)))$ field operations.
Our construction reduces the expansion domain from
$N\ipdim$ to $N\ipdim/r$, at the cost of additionally
expanding the shared inputs.
When cross-term \SPFSS\ expansion dominates, this yields
approximately $r$-fold savings in \PRG\ calls and field
operations.
In this regime, setting $r=64$, as in our benchmarks,
gives approximately $64$-fold savings; see
\cref{sec:evaluation} for the security parameters.  \\

\subsection{A PCG for Matrix Triples}
\label{sec:mm-pcg}
At first glance, our PCG for inner-product triples appears to
yield a PCG for matrix triples directly, since each entry of
$AB$ is an inner product between a row of $A$ and a column
of $B$.
However, for $A,B\in\bbF^{\mmdim\times\mmdim}$, each row
of $A$ and each column of $B$ is reused across $\mmdim$
inner products.
Independently generated inner-product triples do not satisfy
this consistency requirement and therefore cannot be directly
assembled into a matrix triple.
We adapt our construction to capture this reuse.

Let $\mmtrip{N}{\mmdim_1}{\mmdim_2}{\mmdim_3}$ denote
$N$ matrix triples, each consisting of independently uniform
$A\in\bbF^{\mmdim_1\times\mmdim_2}$ and
$B\in\bbF^{\mmdim_2\times\mmdim_3}$, and their product
$C=AB$, with party $P_b$ holding
$(\ashare{A}_b,\ashare{B}_b,\ashare{C}_b)$.
We first construct a PCG for square matrix triples, abbreviated
$\mmtripsq{N}{\mmdim}:=\mmtrip{N}{\mmdim}{\mmdim}{\mmdim}$,
and then extend it to rectangular matrices.
Our construction first generates
$\mmtrip{N\mmdim/r}{\mmdim}{r}{\mmdim}$, where
$r\mid\mmdim$ is the QA-DSSD reuse parameter, and locally
combines these triples to obtain $\mmtripsq{N}{\mmdim}$.

\subsubsection{Encoding matrix multiplication as a polynomial inner product}
To capture the reuse of rows and columns, we encode matrix
multiplication as an inner product of polynomial vectors.
We first describe an encoding for $\mmtrip{d}{d}{r}{d}$,
where $d$ and $r$ are the parameters of the \DSSD\ assumption,
before generalizing to
$\mmtrip{N\mmdim/r}{\mmdim}{r}{\mmdim}$.

\smallskip
\noindent\textbf{Warm-up encoding.}
Define the rings
\[
\begin{aligned}
\ringR_0&=\bbF[X,Y]/(X^d-1,Y^d-1),\\
\ringR_1&=\bbF[X,Z]/(X^d-1,Z^d-1),\\
\ringR&=\bbF[X,Y,Z]/(X^d-1,Y^d-1,Z^d-1).
\end{aligned}
\]
Let $\arr f=(f_1,\ldots,f_r)\in\ringR_0^r$ and
$\arr g=(g_1,\ldots,g_r)\in\ringR_1^r$.
Write $\widehat{\arr f},\widehat{\arr g}\in\ringR^r$ for their
component-wise natural lifts to $\ringR$, and set
$h=\langle\widehat{\arr f},\widehat{\arr g}\rangle$.

Let $\Omega$ be the set of $d$-th roots of unity in $\bbF$.
Fix an ordering of $\Omega$ and use its elements to index
matrix rows and columns.
For each $\omega_X\in\Omega$, define
$A_{\omega_X}\in\bbF^{d\times r}$ and
$B_{\omega_X}\in\bbF^{r\times d}$ by
\[
A_{\omega_X}[\omega_Y,i]=f_i(\omega_X,\omega_Y),
\qquad
B_{\omega_X}[i,\omega_Z]=g_i(\omega_X,\omega_Z),
\]
for $\omega_Y,\omega_Z\in\Omega$ and $i\in[r]$, and let
$C_{\omega_X}=A_{\omega_X}B_{\omega_X}$.

Recall that CRT isomorphism
$\phimap:\ringR\to\bbF^{d^3}$ maps a polynomial to its
evaluations on $\Omega^3$.
Since $\widehat f_i$ is independent of $Z$ and $\widehat g_i$ is
independent of $Y$, 
$\forall (\omega_X,\omega_Y,\omega_Z)\in\Omega^3$,
\[
\begin{aligned}
h(\omega_X,\omega_Y,\omega_Z)
&=\sum_{i=1}^{r}f_i(\omega_X,\omega_Y)g_i(\omega_X,\omega_Z)\\
&=\sum_{i=1}^{r}A_{\omega_X}[\omega_Y,i]B_{\omega_X}[i,\omega_Z]\\
&=C_{\omega_X}[\omega_Y,\omega_Z].
\end{aligned}
\]
Thus, $\phimap(h)$ contains all entries of the $d$ products
$A_{\omega_X}B_{\omega_X}$.
The shared variable $X$ indexes the $d$ matrix products,
while $Y$ and $Z$ index the rows and columns of each
product, respectively.
In particular, varying $\omega_Z$ reuses the same row of
$A_{\omega_X}$, and varying $\omega_Y$ reuses the same
column of $B_{\omega_X}$. Thus, $(\arr f,\arr g,h)$ encodes $d$ matrix products
of dimensions $d\times r$ and $r\times d$.

\smallskip
\noindent\textbf{General encoding.}
To encode $N'$ products of $\mmdim\times r$ and
$r\times\mmdim$ matrices, replace $X,Y,Z$ with pairwise
disjoint variable sets $\mathbf X,\mathbf Y,\mathbf Z$
of sizes
$n_X=\lceil\log_d N'\rceil$ and 
$n_Y=n_Z=\lceil\log_d\mmdim\rceil$.
Define
\[
\begin{aligned}
\ringR_0
&=\bbF[\mathbf X,\mathbf Y]/
  (V^d-1\mid V\in\mathbf X\cup\mathbf Y),\\
\ringR_1
&=\bbF[\mathbf X,\mathbf Z]/
  (V^d-1\mid V\in\mathbf X\cup\mathbf Z),\\
\ringR
&=\bbF[\mathbf X,\mathbf Y,\mathbf Z]/ (V^d-1\mid V\in\mathbf X\cup\mathbf Y\cup\mathbf Z).
\end{aligned}
\]
We call $\mathbf X$ the \emph{batching variables}, as they
index the matrix products, and $\mathbf Y,\mathbf Z$ the
\emph{exclusive variables}, as they occur in only one of
the two input rings.

For $\arr f\in\ringR_0^r$ and $\arr g\in\ringR_1^r$,
let $\widehat{\arr f},\widehat{\arr g}\in\ringR^r$ be their
natural lifts and set
$h=\langle\widehat{\arr f},\widehat{\arr g}\rangle$.
Applying the preceding evaluation-based encoding, with
tuples of roots of unity replacing individual roots, yields
$d^{n_X}$ products of $d^{n_Y}\times r$ and
$r\times d^{n_Z}$ matrices.
Selecting $N'$ products and restricting each to fixed sets
of $\mmdim$ rows and $\mmdim$ columns gives the desired
encoding.

\subsubsection{PCG construction} 
\label{subsec:mm-pcg-construction}
Let $\ringR_0,\ringR_1,\ringR$ be the rings defined above,
with $N'=N\mmdim/r$.
By the preceding encoding, generating matrix triples reduces
to generating a length-$r$ inner-product triple over $\ringR$
whose inputs lie in $\ringR_0^r$ and $\ringR_1^r$.
Specifically, let $\arr f\in\ringR_0^r$ and
$\arr g\in\ringR_1^r$ be independently uniform, and set
$h=\langle\hat{\arr f},\hat{\arr g}\rangle\in\ringR$.
Each party $P_b$ receives
$(\ashare{\arr f}_b,\ashare{\arr g}_b,\ashare{h}_b)$.
We denote this correlation by $\iptripR{\ringR}{r}$,
with the input rings $\ringR_0,\ringR_1$ understood. 

\smallskip
\noindent\textbf{PCG for
$\iptripR{\ringR}{r}$.}
We adapt the construction in \cref{sec:ip-pcg} to the
input rings $\ringR_0,\ringR_1$ and the product ring $\ringR$.
Let $m_0=|\mathbf X\cup\mathbf Y|=|\mathbf X\cup\mathbf Z|$,
$m=|\mathbf X\cup\mathbf Y\cup\mathbf Z|$,
$M_0=d^{m_0}$, and $M=d^m$.
Let $c,t,q,r$ be as in \cref{sec:prelim}, with $q=r>1$.
For $b\in\bin$, let $\Adist{\ringR_b}{c}$ and
$\Ldist{\ringR_b}{t}{r}$ be the corresponding
public-parameter and noise distributions.
Products involving both $\ringR_0, \ringR_1$ are taken in $\ringR$
via their natural lifts.

Independently sample the public parameters
$\arr a_0\sample\Adist{\ringR_0}{c}$ and
$\arr a_1\sample\Adist{\ringR_1}{c}$.
For each $i\in[c]$, the dealer samples
$\arr s_i\sample\Ldist{\ringR_0}{t}{r}$ and
$\arr e_i\sample\Ldist{\ringR_1}{t}{r}$, and forms
\[
S=(\arr s_1\ \cdots\ \arr s_c)\in\ringR_0^{r\times c},
\qquad
E=(\arr e_1\ \cdots\ \arr e_c)\in\ringR_1^{r\times c}.
\]
Define $\arr f=S\arr a_0$ and $\arr g=E\arr a_1$.
Under \DSSD\ over $\ringR_0$ and $\ringR_1$, these inputs
are jointly pseudorandom given the public parameters.

As in \cref{sec:ip-pcg}, the dealer shares $S$ and $E$
columnwise using $2c$ instances of $t$-\SPFSS\ with
domain $\bbZ_d^{m_0}$ and range $\bbF^r$:
for each $i\in[c]$, it invokes
$t\text{-}\SPFSS.\Gen(1^\lambda,\arr s_i)$ and
$t\text{-}\SPFSS.\Gen(1^\lambda,\arr e_i)$.
After expanding their keys, the parties locally compute
shares of $\arr f$ and $\arr g$.
It remains to share
\[
h=\langle\hat{\arr f},\hat{\arr g}\rangle
=\arr a_0^\top Q\arr a_1,
\qquad Q=S^\top E\in\ringR^{c\times c}.
\]
By the shared-support argument in \cref{sec:ip-pcg},
each entry of $Q$ is at most $t^2$-sparse.
The dealer therefore invokes
$t^2\text{-}\SPFSS.\Gen(1^\lambda,Q[i,j])$
for each $(i,j)\in[c]^2$, with domain $\bbZ_d^m$
and range $\bbF$.
Each party expands these keys and locally computes
$\ashare{h}_b=\arr a_0^\top\ashare{Q}_b\arr a_1$,
completing the ring-level construction.

\subsubsection{From $\mmtrip{N\mmdim/r}{\mmdim}{r}{\mmdim}$ to $\mmtripsq{N}{\mmdim}$} 
Partition the triples in \mmtrip{N\mmdim/r}{\mmdim}{r}{\mmdim}
into $N$ groups of $\mmdim/r$ triples each. For each group
$(A_j,B_j,C_j)_{j\in[\mmdim/r]}$, set
\[
A=[A_1\mid\cdots\mid A_{\mmdim/r}],\qquad
B=\begin{bmatrix}B_1\\\vdots\\B_{\mmdim/r}\end{bmatrix},
\qquad
C=\sum_{j=1}^{\mmdim/r}C_j.
\]
Then $A,B,C\in\bbF^{\mmdim\times\mmdim}$ and
$AB=\sum_{j=1}^{\mmdim/r}A_jB_j=\sum_{j=1}^{\mmdim/r}C_j=C$.
\\

\noindent\textbf{Extension to rectangular matrices.} 
The above construction extends to $\mmtrip{N}{\mmdim_1}{\mmdim_2}{\mmdim_3}$, where $\mmdim_1$,$\mmdim_2$,$\mmdim_3$ are 
not necessarily equal and 
 $r\mid \mmdim_2$, by choosing the rings $\ringR_0$, $\ringR_1$,
and $\ringR$ with $n_X=\lceil\log_d(N\mmdim_2/r)\rceil$,
$n_Y=\lceil\log_d \mmdim_1\rceil$, and $n_Z=\lceil\log_d \mmdim_3\rceil$.
Let $M_0=d^{n_X+n_Y}$, $M_1=d^{n_X+n_Z}$, and
$M=d^{n_X+n_Y+n_Z}$.

\subsubsection{Regular noise and variable partitioning}
\label{sec:monomial-partitioning}
For our implementation, we instantiate the construction with
regular noise \Lreg, following prior
works~\cite{bcgikrs20,bccd23,bgihn26pir,whtpcg,kprr25ssd,lxyy25field}.
Regular noise reduces expansion costs by selecting one
position in each of $t$ public, equal-sized coefficient blocks.
For example, in $\bbF[U,V,W]/(U^2-1,V^2-1,W^2-1)$,
the support $(0001\mid0010)$ selects $VW,UV$ under
lexicographic monomial indexing~\cite{lxyy25field,bdhv25}.
The blocks fix the exponent of $U$ and are indexed by
$1,U$; we call this partitioning \emph{along $U$}.
More generally, partitioning along $\ell$ variables groups
monomials by their exponents on those variables, giving
$t=d^\ell$ equal-sized blocks.
Sampling one position per block realizes regular noise
under the corresponding monomial ordering.
Our key observation is that the partitioning variables
determine the block structure---and hence the sharing
cost---of $S^\top E$.

\smallskip
\noindent\textbf{Partitioning along batching variables.}
We first recover the standard regular-noise savings of
prior work~\cite{bcgikrs20,bccd23,bgihn26pir,whtpcg,kprr25ssd,lxyy25field}.
When inputs and their product belong to the same ring, the standard approach partitions both inputs along the same set of variables. In our setting, these are the shared batching variables.
Specifically, for $\ell\leq n_X$, partition $s\in\ringR_0$
and $e\in\ringR_1$ along the same $\ell$ variables
$\mathbf X'\subseteq\mathbf X$.
Input blocks indexed by $(\mathbf X')^{\arr\alpha}$ and
$(\mathbf X')^{\arr\alpha'}$ contribute to output block
$(\mathbf X')^{\arr\alpha+\arr\alpha'}$, with addition
in $\bbZ_d^\ell$. For each output block, exactly $t$ pairs of input blocks contribute at most one monomial each.
Thus, $se$ has $t$ blocks of size $M/t$, each at most
$t$-sparse.
The same bound holds for each entry of $S^\top E$,
since shared supports within each input column prevent
the sum over $r$ products from introducing additional
non-zero positions.
Consequently, $S,E$ require $2ct$ \DPF{}s with domain
size $M_0/t$ and range $\bbF^r$, while $S^\top E$
requires $c^2t$ instances of $t$-\SPFSS\ with domain
size $M/t$ and range $\bbF$.
Using \SPFSSdpf\ and $\rho_j$ from \cref{thm:ip-pcg}
gives at most $2cM_0\rho_r+c^2tM\rho_1$ \PRG\ calls
per party, a factor of $t$ below the uniform-noise bound
$2ctM_0\rho_r+c^2t^2M\rho_1$.

\smallskip
\noindent\textbf{Partitioning along exclusive variables.}
Our distinct input rings permit a better choice.
For $\ell\leq n_Y=n_Z$, partition $s$ along $\ell$
variables $\mathbf Y'\subseteq\mathbf Y$ and $e$ along
$\ell$ variables $\mathbf Z'\subseteq\mathbf Z$.
Input blocks $(\mathbf Y')^{\arr\beta}$ and
$(\mathbf Z')^{\arr\gamma}$ contribute to output block
$(\mathbf Y')^{\arr\beta}(\mathbf Z')^{\arr\gamma}$.
Since these variables occur in only one input ring each,
distinct input-block pairs map to distinct output blocks.
Hence, $se$, and by the shared-support argument each entry
of $S^\top E$, has $t^2$ blocks of size $M/t^2$, each
at most $1$-sparse.
Sharing $S^\top E$ therefore requires $c^2t^2$ \DPF{}s
with domain size $M/t^2$ and range $\bbF$; the input \DPF key
counts, domains, and ranges are unchanged.
This gives a total bound of $2cM_0\rho_r+c^2M\rho_1$
\PRG\ calls per party, removing a further factor of $t$
from the cross-term $S^\top E$'s contribution.
Crucially, this contribution operates over the larger ring:
$M/M_0=d^{n_Y}$ grows with the matrix dimension.
In our parameter regime, $c^2M\rho_1$ dominates
$2cM_0\rho_r$, so the total \PRG-call bound decreases
by nearly a factor of $t$.
The construction also avoids general-purpose multipoint
\SPFSS, simplifying distributed key generation
(\cref{sec:mm-distributed-gen}), while leaving CRT
costs unchanged.

\smallskip
\noindent\textbf{Optimized construction.}
Combining regular noise with exclusive-variable
partitioning, $\mmpcg{N}{\mmdim}{\mmdim}{\mmdim}$ requires
the following \DPF\ keys per party:
\begin{itemize}[leftmargin=1.5em,itemsep=1pt,topsep=2pt]
    \item $S,E$: $2ct$ keys with domain size $M_0/t$ and range
    $\bbF^r$;
    \item $S^\top E$: $c^2t^2$ keys with domain size $M/t^2$ and range
    $\bbF$.
\end{itemize}

The following theorem summarizes our result for PCG for matrix triples.

\begin{theorem}[PCG for matrix triples]
\label{thm:mm-pcg}
Let the parameters be as in
\cref{subsec:mm-pcg-construction}, with $r\mid\mmdim$
and $t=d^\ell$ for $\ell\leq n_Y=n_Z$.
Assume that $\DSSD(\ringR_b,c,t,r,r,\Lreg_{\ringR_b})$ holds
for $b\in\bin$ and that $\DPF$ is secure. 
Then $\mmpcg{N}{\mmdim}{\mmdim}{\mmdim}$ is a secure
PCG for $\mmtripsq{N}{\mmdim}$.

Recall that $M_0 = Nk^2/r$ and $M = Nk^3/r$. Let $\rho=\lceil\log_2|\bbF|\rceil$ and
$\rho_j=1+\lceil j\rho/(\lambda+2)\rceil$.
The following bounds hold per party, excluding
public-parameter preprocessing:
\begin{itemize}[leftmargin=1.5em,itemsep=1pt,topsep=2pt]
  \item The seed has at most
  $c^2t^2((\lambda+2)\lceil\log_2(M/t^2)\rceil+\lambda+\rho)
  +2ct((\lambda+2)\lceil\log_2(M_0/t)\rceil+\lambda+r\rho)$
  bits.

  \item $\Expand$ makes at most
  $c^2M\rho_1+2cM_0\rho_r$ \PRG\ calls.

  \item $\Expand$ performs $c^2$ CRT transforms over
  $\ringR$ and $cr$ over each of $\ringR_0,\ringR_1$,
  together with at most $4(c^2+1)M+8crM_0$ additional
  field operations, totaling
  $\bigO(c^2M\log M+crM_0\log M_0)$ operations in $\bbF$.
\end{itemize}
\end{theorem}

\begin{proof}[Proof sketch]
Correctness and security follow as in the proof of
\cref{thm:ip-pcg}, using \DSSD\ with \Lreg\ over
$\ringR_0$ and $\ringR_1$, together with $\DPF$ correctness
and security.
The local conversion to matrix triples preserves both
properties.
\end{proof}

\subsection{Generating multiple seeds}
\label{sec:mm-batching}
Our construction extends from one seed to $Q>1$ seeds
by setting $q=Qr$ and assuming
$\DSSD(\ringR_b,c,t,q,r,\Lreg_{\ringR_b})$ for $b\in\bin$.
The dealer jointly executes $Q$ instances of $\Gen$,
using independent public-parameter vectors for each instance.
For each input ring, it samples $c$ independent noise vectors
from $\Ldist{\ringR_b}{t}{q}$ and splits each into $Q$
blocks of length $r$.
Consequently, corresponding columns of $S$ across instances
share a support, as do those of $E$.

The dealer can therefore share the input matrices and their
per-instance cross-terms jointly using $2ct$ \DPF{}s with
domain size $M_0/t$ and range $\bbF^q$, and $c^2t^2$
\DPF{}s with domain size $M/t^2$ and range $\bbF^Q$,
respectively.
Only the ranges grow; the \DPF\ count is unchanged.
This amortizes the support-dependent cost of distributed
\DPF\ key generation across $Q$ seeds
(\cref{sec:mm-distributed-gen}).

\subsection{Removing the dealer}
\label{sec:mm-distributed-gen}

We replace the trusted dealer with a semi-honest two-party
protocol that jointly generates $Q$ PCG seeds
(\cref{sec:mm-batching}).
We focus on $d=2$ and $t=2^\ell$, as in all our benchmarks.
Recall that $\Gen$ samples $S,E$, computes $S^\top E$,
and generates \DPF\ keys for sharing these matrices.
We use the distributed \DPF\ key-generation protocol
of~\cite{gyw23halftree}, denoted \DPFKeygen, which takes
XOR shares of a special point (or, noise support position) and additive shares of
its payload (or, the polynomial coefficient) and gives each party a \DPF\ key.
It therefore remains to generate these input shares.

\noindent\textbf{Shares of support positions.}
For each block in each column of $S$ and $E$, party $P_b$
independently samples
$\xshare{\alpha}_b\sample\bbZ_2^{m_0-\ell}$.
The XOR of the parties' shares specifies a uniform position
within that block.
The resulting $2ct$ positions are reused across all $Q$ seeds.

By exclusive-variable partitioning
(\cref{sec:monomial-partitioning}), each input-block pair
determines a distinct product block within the corresponding
entry of $S^\top E$.
To derive shares of its selected position, each party
zero-pads its two input-position shares into the output
block's coordinate space and XORs them.
This space has dimension $m-2\ell$ and omits the variables
identifying the output block.
Since exponent addition is modulo $2$, the resulting
shares specify the product position without interaction.

\noindent\textbf{Shares of coefficients.}
For each seed, collect the $ct$ coefficient vectors of $S$
as rows of $U\in\bbF^{ct\times r}$ and those of $E$
as columns of $V\in\bbF^{r\times ct}$.
Each vector contains the $r$ coefficients at one selected
position in one column.
The entries of $UV$ are then precisely the coefficients
of the corresponding product blocks of $S^\top E$.

Since the input coefficients are independently uniform,
a random matrix triple $(U,V,UV)$ supplies all required
coefficient shares.
Generating $Q$ seeds therefore consumes $Q$ matrix triples
of dimensions $(ct\times r)\cdot(r\times ct)$.

From the above, it can be seen that generating shares of the supports is local, while coefficient generation and \DPFKeygen\ consume correlated randomness. This correlated randomness can itself be generated using PCGs. In fact, in Appendix \ref{app:bootstrapping}, we show how, by reserving a portion of each PCG's output to generate the next batch of seeds, parties can continue generating new seeds
without additional external preprocessing after initialization.

\smallskip

\noindent\textbf{Cost of seed generation.}
Given the required correlated randomness,
\DPFKeygen~\cite{gyw23halftree} for domain size $D$
and range $\bbF^L$ communicates
$\bigO(\lambda\log D+L\log|\bbF|)$ bits.
Our optimized implementation generates $Q=128$ seeds
with $2.48$\,GB of total communication.
These expand to $2{,}097{,}152$ triples of
$256\times256$ matrices, occupying $1.65$\,TB per party
in the 32-bit representation---approximately
$664\times$ the communication.
Appendix~A additionally accounts for generating
the consumed correlations.

\section{Convolution and Authenticated Triples}
\label{sec:extensions}

\subsection{Convolution Triples}
\label{sec:conv-pcg}
Building on our matrix-triple PCG, we give the first practical
PCG for convolution triples.
For an input $X\in\bbF^{h\times w\times c_i}$ and filters
$W\in\bbF^{c_o\times f\times f\times c_i}$, their stride-one,
unpadded convolution $C=W\star X$ has dimensions
$c_o\times h_o\times w_o$, where $h_o=h-f+1$ and $w_o=w-f+1$.
A convolution triple consists of additive shares of
independently uniform $W$ and $X$ and their convolution $C$.

While convolution can be realized using matrix multiplication, the standard \emph{im2col}
reduction~\cite{chellapilla2006im2col}, used
by~\cite{securenn,xu2024verifyml}, duplicates each input
element up to $f^2$ times across overlapping windows,
introducing redundant computation or communication.
We instead use \emph{kn2row}~\cite{vasudevan2017kn2row},
which avoids input duplication.
Collecting values across input channels gives $hw$ input
vectors and $c_of^2$ filter vectors, each of length $c_i$.
Arranging the filter vectors as rows and the input vectors
as columns computes all pairwise inner products in one
matrix multiplication; summing appropriately aligned
entries recovers the convolution.
The exact reduction appears in Appendix~\ref{app:conv-reduction}.
The resulting convolution-triple PCG has the same seed size
and \PRG-call count as the underlying matrix-triple PCG,
with at most $Nc_oh_ow_o(f^2-1)$ additional field additions
per party during expansion.

\subsection{Authenticated Matrix Triples}
\label{sec:auth-pcg}

Let $\bbF$ be a finite field with $|\bbF|\geq2^{\statpar}$,
where $\statpar$ is the statistical security parameter.
Following~\cite{bcgikrs20}, we extend our matrix-triple PCG
to generate authenticated triples under a shared global
MAC key $\Delta\in\bbF$.
Recall that expansion maps shares of $S,E,S^\top E$ to
matrix-triple shares using $\phimap$ and local
operations.
For fixed public parameters, these operations are
$\bbF$-linear; applying them also to shares of
$\Delta S,\Delta E,\Delta(S^\top E)$ yields
the corresponding MAC shares.

Since multiplication by $\Delta$ does not enlarge support,
each sparse polynomial and its MAC can be shared jointly
using \DPF{}s with doubled payload dimension.
Specifically, we use $2ct$ \DPF{}s with domain size $M_0/t$
and range $\bbF^{2r}$ to share $(S,\Delta S)$ and
$(E,\Delta E)$, and $c^2t^2$ \DPF{}s with domain size
$M/t^2$ and range $\bbF^2$ to share
$(S^\top E,\Delta(S^\top E))$.
The \DPF\ count and domains are unchanged, so
authentication increases the seed size, \PRG-call count,
and expansion field-operation count by at most $2\times$.

The same construction yields authenticated convolution
triples, since the local reshaping and summation used in
the convolution reduction are also $\bbF$-linear.

\section{Implementation}
\label{sec:spfss-fft-impl}
\noindent Before describing our implementation, we present two
further optimizations: one cryptographic and one systems-level.

\noindent\textbf{Optimizing \DPF\ expansion via early termination.}
\phantomsection
\label{sec:sysopt-expand}
\label{sec:matmul-early-term}
\DPF\ full-domain evaluation for computing $S^\top E$ is almost all of the expansion 
cost~\cite{kprr25ssd,arr2294dmpf}, and is dominated by \PRG\ calls.
We adapt early termination~\cite{bgi16}, previously used
for Boolean outputs~\cite{sigma, etoram20}, to field-valued \DPF{}s. Stopping
the GGM tree~\cite{ggm86} $e$ levels early replaces the single field element at each leaf
with a vector of $2^e$ field elements. Each leaf has length $\lambda+1$ bits and can supply
four 32-bit field elements,
allowing two levels of early termination at $4\times$ fewer \PRG calls. We terminate four levels, getting an approximately $8\times$ reduction in \PRG calls in total, with little benefit beyond $e=4$.

Now, distributed key generation must construct shares of a
payload-weighted one-hot vector from XOR shares of the
position $\alpha_e = \alpha \bmod 2^e$ and additive shares of $u$:
for example, $e=2$, $\alpha_e=2$ gives $\arr u_e=(0,0,u,0)$.
Naively, the parties evaluate $2^e$ equality tests, convert
their outputs to arithmetic shares~\cite{demmler2015aby},
and multiply by each payload.
Even with positions reused across $Q$ seeds, the payload
multiplications communicate $\bigO(Q2^e\rho)$ bits.
Instead, the vector $\arr u_e$ is itself a point function:
a second \DPF\ with domain size $2^e$ and range $\bbF^Q$
generates all $Q$ vectors' shares using
$\bigO(\lambda e+Q\rho)$ communicated bits, given
preprocessing~\cite{gyw23halftree}, where
$\rho=\lceil\log_2|\bbF|\rceil$.

\noindent\textbf{Optimizing FFT via tiling.}
The standard FFT computes the CRT map
$\phimap(h)=(h(\boldsymbol{\omega}))_{\boldsymbol{\omega}\in\Omega^m}$
in $\bigO(M\log M)$ field operations.
With $d=2$, it specializes to the Walsh--Hadamard
transform (WHT), requiring only field additions and
subtractions~\cite{whtpcg}.
Our Mersenne-prime fields
also permit inexpensive modular reduction.
However, a straightforward WHT processes one variable
per pass, repeatedly reading and writing the entire
coefficient array, making it limited by the memory bandwidth and latency. 
Toward this, we use tiling in both CPU and GPU implementations~\cite{bailey90fft,govindaraju08fft}. 
We perform several variable-wise stages while each tile of data remains
in on-chip, reducing off-chip accesses to memory.
Tiling accelerates the transform by $4.2\times$
on CPUs and $2.6\times$ on GPUs (\cref{tab:micro-fft-fp}).

\noindent\textbf{Implementation.}
We implement our PCGs for CPUs and GPUs with $108$K lines of C++ and CUDA code.
Our GPU implementation builds on \textsc{Orca}~\cite{orca}
and \textsc{Sigma}~\cite{sigma}, reusing their
implementation of AES on the GPU, while our CPU implementation uses
OpenMP~\cite{openmp52}, AVX-512, and VAES
intrinsics~\cite{intelIntrinsics}.
We support the Mersenne-prime fields
$\bbF_{2^{31}-1}$ and $\bbF_{2^{61}-1}$.
For semi-honest triples, we use half-tree
DPFs~\cite{gyw23halftree} with a fixed-key AES-128
PRG at the leaves~\cite{gkwy20fixedkey}.
For authenticated triples, we use the DPF construction
of Boyle et al.~\cite{bgi16}, for which maliciously
secure distributed key generation is
known~\cite{bcgikrs20}.

\noindent\textbf{\tool}. We integrate our contributions into \tool, the first end-to-end PCG-based system for generating matrix and convolution triples on either CPUs and GPUs\footnote{We will make our code publicly available.}.

\section{Evaluation}
\label{sec:evaluation}

PCGs underpin state-of-the-art OT and VOLE
implementations~\cite{bcgikrs19,ferret,eacodes,rrt23}.
For more complex correlations, however, the computational overhead may outweigh the communication savings, leaving their practical competitiveness unclear.
We evaluate \tool to answer two primary questions:
\begin{enumerate}
\item Can PCG-based generation of matrix and convolution
triples outperform state-of-the-art OT- and HE-based
approaches in runtime?
\item How much communication does \tool save relative
to these approaches?
\end{enumerate}

We also quantify the benefits of GPU acceleration
and the impact of our systems optimizations
(\cref{sec:spfss-fft-impl}) on seed generation
and expansion.

\noindent\textbf{Hardware setup.}
We run both parties on a dual-socket server with
two Intel Xeon Platinum 8462Y+ CPUs, each with
$32$ cores and $64$ hardware threads, $503$\,GiB
of DRAM, and two NVIDIA H100 GPUs with $94$\,GB
of memory each.
Each party is bound to a separate socket, allocates
memory only on that socket, and uses a dedicated GPU.
We use \texttt{tc} to emulate a LAN with
$10$\,Gbps bandwidth and $0.05$\,ms RTT.

\noindent\textbf{Parameters.}
We use Mersenne prime fields $\bbF_{2^{31}-1}$ for plain matrix and
convolution triples and $\bbF_{2^{61}-1}$ for
authenticated triples.
These permit inexpensive modular
reduction~\cite{lxy24mersenne}; the larger field
also accommodates $\statpar=40$ for authentication.
We instantiate \DSSD with regular noise and
$(c,t)=(4,64)$, targeting $\secpar=128$ against
known \QASD attacks~\cite{bccd23, bgihn26pir}.
For plain matrix and convolution triples, we set
$r=64$ and $Q=128$, giving $q=Qr=8192$, and
use support and multiplier reuse~\cite{bgihn26pir}.
For authenticated triples, we use $q=r=64$.
Boyle et al.'s scalar-triple PCG~\cite{bcgikrs20} baseline uses $(c,t)=(4,16)$.
OT-based baselines target $\secpar=128$ and,
where applicable, $\statpar=40$.
\Cref{tab:eval-domains} lists the arithmetic
domains used by the evaluated frameworks.

\noindent\textbf{HE-based baselines.}
Our primary baselines are AHE-based protocols,
which underpin matrix multiplication and convolution
in state-of-the-art systems for secure machine learning
and other practical workloads: Bolt~\cite{bolt},
Bumblebee~\cite{bumblebee}, Rhombus~\cite{rhombus},
Cheetah~\cite{cheetah}, Octopus~\cite{octopus},
and GPU-accelerated Troy~\cite{pencil, troy}.
These protocols compute the operations directly,
rather than generating triples.
To obtain triples, each party samples random
input shares and computes its local product.
Two HE-based cross-term evaluations then supply
shares of $\ashare{A}_0\circ\ashare{B}_1$ and
$\ashare{A}_1\circ\ashare{B}_0$, where $\circ$
denotes matrix multiplication or convolution.
Combining these with the local products yields
shares of $A\circ B$.
We require exact triples; the corresponding
HE parameter choices and modifications are
detailed in \cref{app:eval-methodology}.

\noindent\textbf{OT-based baseline.}
For completeness, we include
SCI-OT~\cite{cryptflow2}, representing OT-based
secure linear algebra.
We apply the same cross-term reduction to
generate triples, covering an alternative whose
communication is substantially higher in our
benchmarks.

\noindent\textbf{PCG-based baselines.}
We also ask whether the efficiency of existing PCG
implementations carries over to matrix and convolution triples.
To this end, we use Boyle et al.'s scalar-triple PCG in libOTe~\cite{bcgikrs20,libote} to generate scalar triples and compose them into the required structured triples.
We report the combined cost of scalar-triple
generation and composition.
Separately, we compare with Li et al.'s direct
matrix-triple PCG~\cite{lxyy25field}.
In the absence of an implementation, we estimate
communication as twice the per-party seed size,
excluding distributed key generation.
In contrast, \tool's reported costs include
distributed seed generation and bootstrapping.

\noindent\textbf{Benchmarks.}
For matrix triples, we evaluate
$(N,k)\in\{(16384,256),(2048,512),(256,1024)\}$,
holding $Nk^3=2^{38}$ fixed
(\cref{tab:micro-matmul-256}).
This keeps \tool's product-ring size
$M=Nk^3/r$ constant while varying the matrix
dimension (\cref{thm:mm-pcg}).
For convolution triples, we evaluate three
$3\times3$, stride-$1$ configurations:
(i) $N=8192$, $h=w=16$, and\footnote{For this configuration alone, we use $r=32$.} $c_i=c_o=32$;
(ii) $N=128$, $h=w=56$, and $c_i=c_o=256$;
and (iii) $N=128$, $h=w=64$, and $c_i=c_o=256$
(\cref{tab:micro-conv}).
These configurations span different spatial and channel dimensions, including the non-power-of-two spatial resolution $56\times56$ used in VGG-16.

\noindent\textbf{Evaluation Methodology.}
Communication is the total bytes sent by both parties.
For \tool's plain triples, runtime includes
expansion and the amortized costs of distributed
seed generation and recursive bootstrapping
(\cref{app:bootstrapping}).
For authenticated triples, we estimate communication
as twice the per-party seed size, following
Li et al.~\cite{lxyy25gr}.
Our distributed seed generation is only semi-honest
secure; integrating known maliciously secure \DPF\
key-generation protocols~\cite{zhang24dpf,bcgikrs20}
remains future work.
For baselines that generate one triple per
invocation, we tune the number of concurrent
instances and report the fastest configuration.
Extrapolated results are marked with $\dagger$.
Appendix~\ref{app:eval-methodology} provides further details on the measurement
procedure.

\begin{table}[t]
\centering
\begin{tabular}{|c|l|l|}
\hline
& \framework{} & Domain \\
\hline
\multirow{5}{*}{\rotatebox[origin=c]{90}{\scriptsize Plain}}
& \makecell[l]{SCI-OT~\cite{cryptflow2}, Bumblebee~\cite{bumblebee}\\
Rhombus~\cite{rhombus}, Troy~\cite{pencil}}
& $\Ztwo{31}$ \\
\cline{2-3}
& Cheetah~\cite{cheetah}, Octopus~\cite{octopus}
& $\Ztwo{31}$ \\
\cline{2-3}
& Bolt~\cite{bolt}
& $\bbF_p$, $p=2147352577$ \\
\cline{2-3}
& Li et al.~\cite{lxyy25field}
& $\bbF_p$, $p=2^{31}-1$ \\
\cline{2-3}
& \textbf{\tool}
& $\bbF_p$, $p=2^{31}-1$ \\
\hline\hline
\multirow{4}{*}{\rotatebox[origin=c]{90}{\scriptsize Authenticated}}
& Overdrive~\cite{overdrive,convoverdrive}
& $\bbF_p$, $p=2^{61}-2{,}031{,}615$ \\
\cline{2-3}
& MatriGear~\cite{matrigear}
& $\bbZ_t$, $t=(2^{64}-3072)^2$ \\
\cline{2-3}
& Li et al.~\cite{lxyy25field}
& $\bbF_p$, $p=2^{61}-1$ \\
\cline{2-3}
& \textbf{\tool}
& $\bbF_p$, $p=2^{61}-1$ \\
\hline
\end{tabular}
\caption{Domains for plain (\cref{sec:eval-mat,sec:eval-conv}) and
authenticated (\cref{sec:micro-auth}) triple generation.}
\label{tab:eval-domains}
\end{table}

\subsection{Matrix triples}
\label{sec:eval-mat}

\begin{table*}[t]
\centering
\begingroup
\setlength{\tabcolsep}{2pt}
\begin{tabularx}{0.9\textwidth}{|l|*{6}{>{\centering\arraybackslash}X|}}
\hline
\multirow[c]{2}{*}{\framework{}}
 & \multicolumn{2}{c|}{$N=16384$, $k=256$}
 & \multicolumn{2}{c|}{$N=2048$, $k=512$}
 & \multicolumn{2}{c|}{$N=256$, $k=1024$} \\
\cline{2-7}
 & Runtime (s) & Comm. (GB)
 & Runtime (s) & Comm. (GB)
 & Runtime (s) & Comm. (GB) \\
\hline
SCI-OT$^\dagger$(CPU)~\cite{cryptflow2} & \makecell{16,803\\(2697$\times$)}
 & \makecell{35150\\($2{\cdot}10^{6}\times$)} & \makecell{15600\\(2713$\times$)}
 & \makecell{34617\\($1.77{\cdot}10^{6}\times$)} & \makecell{14821\\(2688$\times$)}
 & \makecell{34351\\($1.76{\cdot}10^{6}\times$)}  \\
\hline

Bolt (CPU)~\cite{bolt} & \makecell{736.6\\(118$\times$)}
 & \makecell{154.46\\(7918$\times$)} & \makecell{944.5\\(164.3$\times$)}
 & \makecell{77.23\\(3959$\times$)} & \makecell{1,159.5\\(210$\times$)}
 & \makecell{38.62\\(1980$\times$)}  \\
\hline
Bumblebee (CPU)~\cite{bumblebee} & \makecell{707.5\\(113$\times$)}
 & \makecell{108.15\\(5544$\times$)} & \makecell{759.6\\(132$\times$)}
 & \makecell{54.08\\(2772$\times$)} & \makecell{763.0\\(138$\times$)}
 & \makecell{27.04\\(1386$\times$)}  \\
\hline
Rhombus (CPU)~\cite{rhombus} & \makecell{464.6\\(74$\times$)}
 & \makecell{108.15\\(5544$\times$)} & \makecell{464.6\\(80$\times$)}
 & \makecell{54.07\\(2772$\times$)} & \makecell{583.1\\(105$\times$)}
 & \makecell{27.04\\(1386$\times$)}  \\
\hline

Troy (GPU)~\cite{pencil, troy} & \makecell{270.3\\(43.4$\times$)}
 & \makecell{171.83\\(8808$\times$)} & \makecell{125.0\\(21$\times$)}
 & \makecell{60.15\\(3083$\times$)} & \makecell{93.2\\(16.9$\times$)}
 & \makecell{30.07\\(1541$\times$)}  \\
\hline
\makecell[l]{Scalar-triple PCG $^\dagger$(CPU)\\ \cite{bcgikrs20,libote}} & \makecell{$6.3{\times}10^{6}$\\($10^{6}\times$)}
 & \makecell{5833\\($3{\cdot}10^{5}\times$)} & \makecell{$6.3{\times}10^{6}$\\($10^{6}\times$)}
 & \makecell{5833\\($3{\cdot}10^{5}\times$)} & \makecell{$6.3{\times}10^{6}$\\($10^{6}\times$)}
 & \makecell{5833\\($3{\cdot}10^{5}\times$)}  \\
\hline
Li et al~\cite{lxyy25field} & $*$
 & \makecell{41.9\\(2148$\times$)} & $*$
 & \makecell{148.2\\(7597$\times$)} & $*$
 & \makecell{558.4\\(28625$\times$)}  \\
\hline\hline
\textbf{\tool (CPU)} & \makecell{36.73\\(5.9$\times$)}
 & 0.020
 & \makecell{32.55\\(5.7$\times$)}
 & 0.020
 & \makecell{31.33\\(5.7$\times$)}
 & 0.020  \\
\hline
\textbf{\tool (GPU)} & 6.23
 & 0.020
 & 5.75
 & 0.020
 & 5.51
 & 0.020  \\
\hline
\end{tabularx}
\endgroup
\caption{Performance for generating $N$ matrix triples of dimension
$k\times k$, with $Nk^3=2^{38}$.
Factors are relative to \tool (GPU).
For Li et al.~\cite{lxyy25field}, $*$ denotes no implementation;
communication is estimated as twice the per-party seed size. A dagger $\dagger$ marks extrapolated results.}
\label{tab:micro-matmul-256}
\end{table*}

\Cref{tab:micro-matmul-256} shows that GPU \tool
generates the evaluated batches in $5.51$--$6.23$\,s,
outperforming GPU Troy~\cite{pencil, troy} by $16.9$--$43.4\times$
and the CPU-based HE baselines by $75$--$210\times$.
Its reported amortized communication is
$0.020$\,GB, at least $1{,}380\times$ smaller
than that of every HE baseline.
Its amortized seed is about $4.5$~MB per party, a stretch of about $1{,}400\times$ for $N=2048$, $k=512$.
These gains are not solely due to GPU acceleration:
even without a GPU, \tool outperforms the best CPU HE baseline in each configuration by $12.7$--$18.6\times$ and is $3.0$--$7.4\times$ faster than 
Troy~\cite{pencil, troy} running on the GPU.
GPU acceleration provides a further
$5.7$--$5.9\times$ speedup over CPU \tool.

The constant-work benchmark explains the
changing relative advantage.
As $k$ increases, \tool's dominant product-ring
work remains fixed, and its runtime changes little.
Troy's runtime instead decreases from
$270.3$\,s to $93.2$\,s.
This trend, together with the declining HE
communication, is consistent with the reduction
in operand and output volume:
$Nk^2$ decreases with $k$ when $Nk^3$ is fixed.

The other baselines communicate substantially more:
SCI-OT uses $34.4$--$35.2$\,TB and scalar-PCG
composition approximately $5.7$\,TB.
The latter still incurs $\bigO(Nk^3)$ communication
despite PCG-generated scalar triples.
Li et al.'s direct matrix-triple PCG avoids this
composition, but its seed-size-based communication
lower bound rises from $41.9$ to $558.4$\,GB as $k$
increases, owing to payloads over a degree-$k$
extension field.

\begin{table*}[t]
\centering
\begingroup
\setlength{\tabcolsep}{2pt}
\begin{tabularx}{\textwidth}{|l|*{6}{>{\centering\arraybackslash}X|}}
\hline
\multirow[c]{2}{*}{\framework{}}
 & \multicolumn{2}{c|}{$N{=}8192$, $h{=}w{=}16$, $c_i{=}c_o{=}32$}
 & \multicolumn{2}{c|}{$N=128$, $h{=}w{=}56$, $c_i{=}c_o{=}256$}
 & \multicolumn{2}{c|}{$N=128$, $h{=}w{=}64$, $c_i{=}c_o{=}256$} \\
\cline{2-7}
 & Runtime (s) & Comm. (GB)
 & Runtime (s) & Comm. (GB)
 & Runtime (s) & Comm. (GB) \\
\hline
SCI-OT$^\dagger$(CPU)~\cite{cryptflow2} & \makecell{998\\(696$\times$)}
 & \makecell{2471\\($1.29{\cdot}10^{5}\times$)} & \makecell{12426\\(1140$\times$)}
 & \makecell{29491\\($1.51{\cdot}10^{6}\times$)} & \makecell{16449\\(1509$\times$)}
 & \makecell{38420\\($1.96{\cdot}10^{6}\times$)}  \\
\hline

Cheetah (CPU)~\cite{cheetah} & \makecell{48.4\\(33.7$\times$)}
 & \makecell{36.55\\(1909$\times$)} & \makecell{183.4\\(16.8$\times$)}
 & \makecell{10.64\\(544$\times$)} & \makecell{308.4\\(28.3$\times$)}
 & \makecell{16.74\\(856$\times$)}  \\
\hline
Octopus (CPU)~\cite{octopus} & \makecell{27.1\\(18.9$\times$)}
 & \makecell{25.56\\(1335$\times$)} & \makecell{208.4\\(19.1$\times$)}
 & \makecell{10.64\\(544$\times$)} & \makecell{326.6\\(30$\times$)}
 & \makecell{16.74\\(856$\times$)}  \\
\hline

Troy (GPU)~\cite{pencil, troy} & \makecell{42.3\\(29.5$\times$)}
 & \makecell{51.56\\(2693$\times$)} & \makecell{67.5\\(6.2$\times$)}
 & \makecell{21.48\\(1098$\times$)} & \makecell{64.3\\(5.9$\times$)}
 & \makecell{37.32\\(1908$\times$)}  \\
\hline

\makecell[l]{Scalar-triple PCG$^\dagger$ (CPU) \\ \cite{bcgikrs20,libote}} & \makecell{$4.4{\cdot}10^{5}$\\($3{\cdot}10^{5}\times$)}
 & \makecell{410\\($2{\cdot}10^{4}\times$)} & \makecell{$5.4{\times}10^{6}$\\($5{\cdot}10^{5}\times$)}
 & \makecell{5024\\($2.6{\cdot}10^{5}\times$)} & \makecell{$7{\times}10^{6}$\\($6.5{\cdot}10^{5}\times$)}
 & \makecell{6562\\($3.4{\cdot}10^{5}\times$)}  \\
\hline\hline
\textbf{\tool (CPU)} & \makecell{9.20\\(6.4$\times$)}
 & 0.019
 & \makecell{65.59\\(6$\times$)}
 & 0.020
 & \makecell{60.85\\(5.6$\times$)}
 & 0.020  \\
\hline
\textbf{\tool (GPU)} & 1.43
 & 0.019
 & 10.90
 & 0.020
 & 10.90
 & 0.020  \\
\hline
\end{tabularx}
\endgroup
\caption{
Convolution-triple generation performance for the configurations
described above. Factors are relative to \tool (GPU). A dagger
$\dagger$ marks extrapolated results.
}
\label{tab:micro-conv}
\end{table*}

\subsection{Convolution triples}
\label{sec:eval-conv}

\Cref{tab:micro-conv} shows that GPU \tool
outperforms GPU Troy by $5.9$--$29.5\times$
and the CPU-based Cheetah and Octopus by
$16.8$--$33.7\times$.
It communicates $544$--$2{,}693\times$ less
than these HE baselines.
CPU \tool is already $2.8$--$5.1\times$
faster than the best CPU baseline in each
configuration, with GPU acceleration providing
a further $5.6$--$6.4\times$ speedup.
SCI-OT and scalar-PCG-based composition are
substantially more expensive in both runtime
and communication.

The speedup over Troy is $29.5\times$ in
configuration~(i), but $\approx6\times$
in~(ii) and~(iii).
Relative performance depends on both HE packing
efficiency and our padding overhead.
Small spatial dimensions can leave ciphertext capacity
underutilized, whereas \tool pads its polynomial
domains to powers of two.
In all three configurations, the nine filter positions
are padded to $16$, increasing that axis by
$16/9\approx1.78$.
Configuration~(ii) additionally pads the $56\times56$
input-position domain to $64\times64$, leaving
approximately $23\%$ unused.
Configurations~(ii) and~(iii) therefore have the same
padded expansion dimensions and identical GPU runtimes.

These padding costs are absent from our power-of-two
matrix benchmarks.
Moreover, HE-based protocols exploit polynomial
convolution directly, whereas \tool uses an
intermediate matrix product.
These differences help explain the smaller gains
for convolution.
Mixed-radix rings using variables of degrees $2$
and $3$ could eliminate filter-axis padding and
reduce unused input positions in configuration~(ii)
to approximately $9\%$; implementing this variant
remains future work.

\begin{table}[t]
\centering
\begingroup
\setlength{\tabcolsep}{1pt}
\begin{tabularx}{\columnwidth}{|l|*{4}{>{\centering\arraybackslash}X|}}
\hline
\multirow[c]{3}{*}{\framework{}}
 & \multicolumn{2}{c|}{$N=4096$, $k=256$}
 & \multicolumn{2}{c|}{$N=512$, $k=512$} \\
\cline{2-5}
 & Runtime & Comm. & Runtime & Comm. \\
 & (s) & (GB) & (s) & (GB) \\
\hline
\makecell[l]{Overdrive$^\dagger$(CPU)\\\cite{overdrive,mpspdz,convoverdrive}} & \makecell{29894\\(5465$\times$)}
 & \makecell{19551\\($4.4{\cdot}10^{5}\times$)} & \makecell{27992\\(5435$\times$)}
 & \makecell{18068\\($4.1{\cdot}10^{5}\times$)} \\

\hline
\makecell[l]{MatriGear (CPU)\\\cite{matrigear} } & \makecell{2235\\(409$\times$)}
 & \makecell{222.8\\(5080$\times$)} & \makecell{2301\\(447$\times$)}
 & \makecell{111.4\\(2541$\times$)} \\

\hline
Li et al~\cite{lxyy25field} & $*$
 & \makecell{138.5\\(3158$\times$)} & $*$
 & \makecell{536.9\\(12247$\times$)} \\

\hline
\textbf{\tool (CPU)} & \makecell{98.8\\(18.1$\times$)}
 & 0.044 & \makecell{81.5\\(15.8$\times$)}
 & 0.044 \\

\hline\hline
\textbf{\tool (GPU)} & 5.47
 & 0.044 & 5.15
 & 0.044 \\

\hline
\end{tabularx}
\endgroup
\caption{Performance for generating $N$ authenticated $k\times k$
matrix triples. Factors are relative to \tool (GPU).
A dagger ($\dagger$) marks extrapolated results;
$*$ marks unavailable Li et al.\ runtimes.}
\label{tab:micro-auth-triples}
\end{table}

\subsection{Authenticated matrix triples}
\label{sec:micro-auth}

We evaluate authenticated matrix triples for
$(N,k)=(4096,256)$ and $(512,512)$, holding
$Nk^3=2^{36}$ fixed (\cref{tab:micro-auth-triples}).
Our baselines are MatriGear and Overdrive,
which natively generate authenticated triples.
MatriGear's implementation covers only part of
its protocol and does not model communication;
we therefore report timings for its implemented
components and estimate communication from its
published analysis.
We also analytically extend Li et al.'s
matrix-triple PCG~\cite{lxyy25field} by pairing
each sparse payload with its MAC, following
our authenticated construction.
For this extension and \tool, communication
is estimated as twice the per-party seed size.

Under these accounting conventions, \tool's
reported runtime is $5.15$--$5.47$\,s on the GPU
and $81.5$--$98.8$\,s on the CPU, compared with
$2235$--$2301$\,s for MatriGear, the fastest
baseline.
This corresponds to improvements of over
$400\times$ on the GPU and $22\times$ on the CPU.
\tool's estimated communication is approximately
$44$\,MB, versus $111.4$--$222.8$\,GB for
MatriGear and $138.5$--$536.9$\,GB for
Li et al.'s authenticated extension.
Overdrive is more expensive in both runtime
and communication.

GPU acceleration provides a $15.8$--$18.1\times$
speedup over CPU \tool for authenticated matrix
triples, compared with $5.7$--$5.9\times$ for
plain triples.
The authenticated configuration combines doubled
\DPF\ payload dimensions with a 61-bit rather than
31-bit field and disables early termination.
Its more computationally demanding expansion
benefits more from GPU acceleration.

\subsection{Impact of Systems Optimizations}

We evaluate the two optimizations described in Section~5:
\DPF\ early termination and FFT tiling.
We also compare the corresponding components against
libOTe~\cite{libote}, a practical PCG framework.
To match its single-threaded implementations, we report
one-thread CPU results alongside our 64-thread and GPU results.

\subsubsection{DPF early termination}
\label{sec:eval-dpf-et}
Table~\ref{tab:micro-dpf-7row} reports two-party key
generation and full-domain evaluation for $4{,}096$ \DPF{}s
with domain size $2^{20}$ and range $\bbF_{2^{31}-1}$.
Terminating four levels early accelerates $\FullEval$
by $5.1\times$ on one CPU thread, $2.6\times$ on
64 threads, and $4.8\times$ on the GPU.
Key generation improves by $12\times$, $15.2\times$,
and $5.1\times$, respectively, while communication
increases by only $14\%$.

Compared with libOTe's single-point \DPF,
our implementation with early termination is
$31\times$ faster at key generation and $29\times$
faster at evaluation on one CPU thread,
using $1.7\times$ the communication.
Our GPU implementation completes both phases in
approximately $0.27$ seconds.

\subsubsection{FFT tiling}
\label{sec:fft}
Table~\ref{tab:micro-fft-fp} compares transforms of
$M=2^{26}$ coefficients over $\bbF_{2^{31}-1}$.
Relative to processing one axis at a time, tiling gives
speedups of $3.3\times$ on one CPU thread,
$4.2\times$ on 64 threads, and $2.6\times$ on the GPU.

We also compare with libOTe's single-threaded negacyclic
NTT for polynomial multiplication modulo $X^M+1$ in
Ring-LPN PCGs~\cite{bcgikrs20}.
Over 31-bit fields, our tiled transform is $7.3\times$
faster on one CPU thread and approximately
$3{,}000\times$ faster on the GPU.
These gains reflect both arithmetic and implementation
differences: our $d=2$ construction enables a simpler
Walsh--Hadamard transform, inexpensive Mersenne-prime
reduction, and tiling.

\section{Related Work}
\label{sec:related-work}

\noindent\textbf{Pseudorandom correlation generators.}
PCGs have been developed for OT and VOLE using
efficient linear codes~\cite{eacodes,rrt23,blockacc26},
and for arithmetic correlations using Ring-LPN,
QA-SD, and related
assumptions~\cite{bcgikrs20,bccd23,lxyy25field,lxyy25gr}.
Prior matrix-triple constructions use inner-product
correlations~\cite{bcgikrs20} or correlated subfield
OLE~\cite{lxyy25field}; already discussed in introduction. 
Concurrent work by Bombar et al.~\cite{bcmm26}
gives theoretical constructions of matrix-triple PCGs
under QA-SD with asymptotically worse complexity than \tool. They also provide a construction under a new twisted-QA-SD assumption, with
performance estimates derived from operation
counts and primitive microbenchmarks, leaving practical performance unclear.

\smallskip
\noindent\textbf{Stationary decoding.}
Kolesnikov et al.~\cite{kprr25ssd}
introduce stationary syndrome decoding to amortize
sparse-noise generation by reusing noise positions
across instances.
Boyle et al.~\cite{bgihn26pir} subsequently introduce
doubly stationary syndrome decoding (DSSD), which
underlies our construction.
We combine
it with a two-subring matrix encoding and exclusive-variable
noise partitions to obtain efficient matrix-triple generation.

\smallskip
\noindent\textbf{Efficient PCG implementations.}
Prior work~\cite{whtpcg} accelerates QA-SD-based OLE
and vector-OLE PCGs using the Walsh--Hadamard transform,
avoiding field multiplications within the transform.
\tool uses this transform for matrix-triple expansion
and reduces memory traffic through CPU cache tiling
and GPU shared-memory tiling.
Our \DPF\ implementation builds on
Half-tree~\cite{gyw23halftree} and prior early-termination
techniques~\cite{bgi16}, adapting early termination
to field-valued outputs with efficient distributed
generation of the enlarged leaf payloads.
Our GPU implementation builds on SIGMA's ~\cite{sigma} implementations
of AES and \DPF.

\smallskip
\noindent\textbf{Other works on structured preprocessing.}
Prior work~\cite{ckrrsw20,matrigear} optimizes HE-based
matrix multiplication and authenticated matrix-triple
generation, while Convolutions in
Overdrive~\cite{convoverdrive} targets authenticated
convolution triples.
These approaches interact to generate structured
correlations directly; \tool instead interacts to
generate compact correlated seeds that expand locally. Liu et al.~\cite{lxyz24} propose PCG-based interactive preprocessing for matrix multiplication with analytically estimated costs, but do not achieve silent generation of matrix triples from compact seeds.

\begin{table}[t]
\centering
\begingroup
\setlength{\tabcolsep}{3pt}
\begin{tabular}{|l|c|c|c|c|c|}
\hline
\multirow[c]{3}{*}{\framework}
  & \multirow[c]{3}{*}{\#Th}
  & \multirow[c]{3}{*}{ET}
  & \multicolumn{2}{c|}{\DPF\ \textsf{Keygen}}
  & \multirow[c]{3}{*}{\makecell{\FullEval\\(s)}} \\
\cline{4-5}
 & & & Runtime & Comm. & \\
 & & & (s) & (MB) & \\
\hline
libOTe~\cite{libote} (CPU) & 1 & --
  & 163 (858$\times$) & 5.35 & 150 (1807$\times$) \\
\hline\hline
\tool (CPU) & 1 & no
  & 63 (332$\times$) & 7.9 & 26 (313$\times$) \\
\hline
\tool (CPU) & 1 & yes
  & 5.3 (28$\times$) & 9 & 5.2 (63$\times$) \\
\hline
\tool (CPU) & 64 & no
  & 6.4 (34$\times$) & 7.9 & 0.75 (9$\times$) \\
\hline
\tool (CPU) & 64 & yes
  & 0.42 (2.2$\times$) & 9 & 0.3 (3.6$\times$) \\
\hline
\tool (GPU) & -- & no
  & 0.97 (5.1$\times$) & 7.9 & 0.4 (4.8$\times$) \\
\hline
\tool (GPU) & -- & yes
  & 0.19 & 9 & 0.083 \\
\hline
\end{tabular}
\endgroup
\caption{Effect of early termination (ET, $e=4$) on 
\DPF\ \textsf{Keygen} and \FullEval\ for $4096$ \DPF{}s
with domain size $2^{20}$ and range $\bbF_{2^{31}-1}$.
\#Th denotes CPU threads per party.
Factors are relative to \tool (GPU) with ET.
\label{tab:micro-dpf-7row}}
\end{table}

\begin{table}[t]
\centering
\begin{tabular}{|l|c|c|c|}
\hline
\framework & Threads & Naive (ms) & Tiled (ms)\\
\hline
libOTe~\cite{libote} & 1 & 7289 (3000$\times$) & -- \\
\hline\hline
\tool (CPU) & 1 & 3287 (1350$\times$) & 1005 (414$\times$) \\
\hline
\tool (CPU) & 64 & 112.5 (46.4$\times$) & 26.9 (11.1$\times$) \\
\hline
\tool (GPU) & -- & 6.31 (2.6$\times$) & 2.43 \\
\hline
\end{tabular}
\caption{Effect of FFT tiling for $M=2^{26}$ coefficients over $\bbF_{2^{31}-1}$. 
Factors are relative to \tool (GPU) with tiling.
\label{tab:micro-fft-fp}}
\vspace{-10pt}
\end{table}

\bibliographystyle{IEEEtran}
\bibliography{references}

\appendices

\section{Bootstrapping distributed seed generation}
\label{app:bootstrapping}
We now discuss the correlations needed for distributed seed generation.
Sampling the coefficients of $S$ and $E$ and computing
those of $S^\top E$ requires $Q$ matrix triples of
dimensions $(ct\times r)\cdot(r\times ct)$ to generate
$Q$ seeds. In addition, \DPFKeygen\ consumes AND
triples and scalar-vector multiplication triples.
A length-$Q$ scalar-vector triple is defined as
$\mmtrip{1}{Q}{1}{1}$.
DPF key generation with payloads in $\bbF^Q$ requires
length-$Q$ scalar-vector triples.
For payloads in $\bbF^q$, we require length-$q$
scalar-vector multiplications, where $q=Qr$.
Each can be implemented using $r$ length-$Q$
scalar-vector triples.

We now describe how to generate these correlations.
Let $B$, $V$, and $M$ denote the PCGs for AND,
vector, and matrix triples, respectively.
We instantiate $B$ using Li et al.'s construction~\cite{lxyy25field}.
For $V$, we use our construction to generate
$\mmtrip{N}{Q}{1}{1}$.
For $M$, recall that our construction for
$\mmdim\times\mmdim$ matrix triples first generates triples
of dimensions $(\mmdim\times r)\cdot(r\times\mmdim)$.
When $\mmdim\geq ct$, restricting these intermediate triples
to the first $ct$ rows and columns gives the triples
required for coefficient generation.

Distributed seed generation for $B$ consumes AND
triples, for $V$ consumes AND and vector triples,
and for $M$ consumes all three
(\cref{fig:pcg-bootstrap-dependencies}).
By reserving part of their outputs for subsequent
seed generation, these PCGs can bootstrap themselves
without further external preprocessing after initialization.

\subsection{Analytical cost of bootstrapping}
\label{app:bootstrapping-analysis}
Although a single execution of distributed seed generation
produces $Q$ PCG seeds, expanding all seeds simultaneously
would require a prohibitive amount of memory. We therefore expand one
seed at a time and amortize the cost of distributed seed
generation across the $Q$ expansions. 
The following analysis derives the amortized cost of
distributed seed generation of all correlations, including the ones consumed during (recursive) bootstrapping.

For each PCG $i\in\{B,V,M\}$, suppose one execution of
distributed seed generation produces $Q_i$ seeds.
Let $A_i$ denote the time required to generate these seeds
and expand them, excluding the cost of generating the
correlations consumed during seed generation.
Let $T_i$ denote the same cost, but including the time
required to generate all consumed correlations.

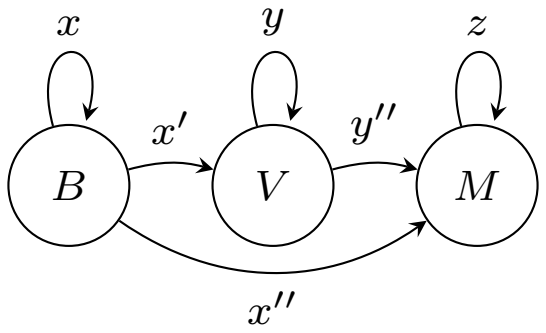
\begin{figure}[!tp]
\centering
\begin{tikzpicture}[
  >=stealth,
  node distance=1.35cm,
  corr/.style={circle,draw,inner sep=1pt,minimum size=8mm,
               font=\footnotesize},
  every edge/.style={draw,->,thin},
  every node/.style={font=\footnotesize}
]
\node[corr] (f) {$B$};
\node[corr,right of=f] (v) {$V$};
\node[corr,right of=v] (m) {$M$};
\path[->]
 (f) edge[loop above] node {$x$} (f)
 (v) edge[loop above] node {$y$} (v)
 (m) edge[loop above] node {$z$} (m)
 (f) edge[bend left=15] node[above] {$x'$} (v)
 (v) edge[bend left=15] node[above] {$y''$} (m)
 (f) edge[bend right=35] node[below] {$x''$} (m);
\end{tikzpicture}
\caption{\normalsize Recursive correlation dependencies.
An edge $i\to j$ indicates that distributed seed generation
for PCG $j$ consumes correlations produced by PCG $i$.
Edge weights are defined in \cref{app:bootstrapping}.}
\label{fig:pcg-bootstrap-dependencies}
\end{figure}

In \cref{fig:pcg-bootstrap-dependencies}, each edge $i\to j$
is labeled with the fraction of PCG $i$'s output from
$Q_i$ seeds consumed to generate $Q_j$ seeds of PCG $j$.
Consider the Boolean-triple PCG first. Generating $Q_B$
seeds costs $A_B$, but consumes a fraction $x$ of the
output generated by those seeds. Consequently,
$T_B=A_B+xT_B$, and hence,
$T_B=\frac{A_B}{1-x}$.

Similarly, generating $Q_V$ vector triple PCG seeds
incurs the direct cost $A_V$, consumes a fraction $y$
of its own output, and requires a fraction $x'$ of
the Boolean-triple PCG's output. Therefore,
$T_V=A_V+x'T_B+yT_V$, which gives
$T_V=\frac{A_V+x'T_B}{1-y}$.

Applying the same reasoning to the matrix multiplication
PCG gives
$T_M=\frac{A_M+x''T_B+y''T_V}{1-z}$.

The amortized time per matrix triple PCG expansion is
$T_M/Q_M$. Communication follows a similar recurrence.

\subsection{Concrete cost of bootstrapping}
\label{sec:bootstrapping-cost}

In our evaluation, we report the amortized cost of bootstrapping.
This only counts a small fraction of the total cost of seed generation
and expansion. However, in a real system, seed generation and expansion
run in full. Our goal in this section is to quantify the \emph{absolute}
cost of bootstrapping and show that it is not prohibitively large.

In \Cref{tab:pcg-amortized-matmul}, we report the parameters
$x,x',x'',y,y''$, and $z$ used to compute the amortized cost
of seed generation, as described in
Appendix~\ref{app:bootstrapping-analysis}.
We also show the runtime and communication of seed generation and expansion
on the GPU and on the CPU with $64$ threads per party.
Seed generation produces $Q$ seeds; ``Expand'' is one expansion.

\begin{table}[t]

\centering
\begingroup
\setlength{\tabcolsep}{4pt}
\begin{tabular}{|l|c|c|c|c|c|c|}
\hline
& \multicolumn{2}{c|}{AND triples} & \multicolumn{2}{c|}{Vector triples} & \multicolumn{2}{c|}{Matrix triples} \\
\hline
\multicolumn{7}{|l|}{PCG parameters}\\
\hline
$q$, $r$, $Q=q/r$ & \multicolumn{2}{c|}{1, 1, 1} & \multicolumn{2}{c|}{$128$, $1$, $128$} & \multicolumn{2}{c|}{$8192$, $64$, $128$} \\
$c$, $t$, $n$ & \multicolumn{2}{c|}{$6$, $27$, $21$} & \multicolumn{2}{c|}{$4$, $64$, $28$} & \multicolumn{2}{c|}{$4$, $64$, $32$} \\
$N'$ & \multicolumn{2}{c|}{$3^{21}$} & \multicolumn{2}{c|}{$2^{28}$} & \multicolumn{2}{c|}{$16384$ ($k=256$)} \\
\hline
\multicolumn{7}{|l|}{Circular bootstrapping parameters (Appendix~\ref{app:bootstrapping})}\\
\hline
$x,x',x''$ & \multicolumn{2}{c|}{$0.0206$} & \multicolumn{2}{c|}{$0.0176$} & \multicolumn{2}{c|}{$0.0160$} \\
$y,y''$ & \multicolumn{2}{c|}{--} & \multicolumn{2}{c|}{$0.0042$} & \multicolumn{2}{c|}{$0.0043$} \\
$z$ & \multicolumn{2}{c|}{--} & \multicolumn{2}{c|}{--} & \multicolumn{2}{c|}{$6.1{\times}10^{-5}$} \\
\hline
\multicolumn{7}{|l|}{Runtime and communication}\\
\hline
 & CPU & GPU & CPU & GPU & CPU & GPU \\
\hline
\makecell[l]{Seed generation\\(s)} & $114.4$ & $31.57$ & $535.4$ & $318.5$ & $163.0$ & $88.06$ \\
\Expand\ (s) & $443.2$ & $6.73$ & $38.37$ & $8.36$ & $35.1$ & $5.49$ \\
\makecell[l]{Seed-gen. comm.\\(GB)} & $0.112$ & $0.150$ & \multicolumn{2}{c|}{$2.430$} & \multicolumn{2}{c|}{$2.484$} \\
\hline
\end{tabular}
\endgroup
\caption{Cost of bootstrapping our matrix-triple PCG. AND triples use \QASD parameters from~\cite{lxyy25field}, while vector and matrix triples use \DSSD parameters based on~\cite{bccd23,bgihn26pir}, all targeting $\lambda=128$ bits of security. We use $\SPFSS=\SPFSSdpf$. }
\label{tab:pcg-amortized-matmul}

\end{table}

\section{Evaluation Methodology}
\label{app:eval-methodology}

\noindent\textbf{Exact HE-based triple generation.}
The cross-term computation in \cref{sec:evaluation}
requires exact shares of each matrix product
or convolution.
Cheetah, Bumblebee, Rhombus, and Octopus use
approximate resharing to reduce the noise
required for function privacy, allowing small
errors in the shared cross-terms
\cite{cheetah,bumblebee,rhombus,octopus}.
We disable this optimization and use noise
flooding targeting $\statpar=40$ for function
privacy.
Polynomial modulus degrees and ciphertext
moduli target $\secpar=128$.
Our comparisons concern exact triple generation
in the domains of \cref{tab:eval-domains},
rather than the frameworks' original
approximate-inference workloads.

\noindent\textbf{Concurrency and extrapolation.}
For baselines that generate one triple per
invocation, we run $K$ independent instances
concurrently for $K\in\{1,2,4,\ldots,64\}$.
For each $K$, we measure the total time to
generate $N$ triples and report the lowest
time across the sweep.
For prohibitively expensive configurations,
including SCI-OT~\cite{cryptflow2}, Overdrive~\cite{overdrive} and libOTe~\cite{libote}, we measure
smaller triple counts and extrapolate runtime
and communication to $N$.
These results are marked with $\dagger$.

\noindent\textbf{PCG accounting.}
For \tool's plain matrix and convolution triples,
we include local expansion and the amortized
costs of distributed seed generation and
recursive bootstrapping, following
\cref{app:bootstrapping}.
Expansion requires no communication.
Reported communication is the total sent
by both parties during seed generation,
including the amortized generation of
consumed correlations.

For the scalar-PCG baseline, generating
$N$ matrix triples of dimension $k$ consumes
$Nk^3$ scalar triples.
We include both their generation and their
use to compute randomly shared matrix products,
which communicates $\bigO(Nk^3)$ field elements.
The convolution baseline similarly includes
scalar-triple generation and composition.

For Li et al.'s matrix-triple
PCG~\cite{lxyy25field}, we estimate communication
as twice its per-party seed size, using regular
noise and $(c,t)=(4,64)$.
No runtime is reported because no implementation
is available.
This seed-size estimate is distinct from a
measurement of distributed seed generation.

For authenticated \tool, we follow the
seed-size-based accounting of
Li et al.~\cite{lxyy25gr}, reporting twice
the per-party authenticated seed size as
estimated communication.
As discussed in \cref{sec:micro-auth}, this
does not measure maliciously secure distributed
seed generation.

\section{Convolution-to-Matrix-Multiplication Reduction}
\label{app:conv-reduction}

Consider a convolution with
input $X\in\bbF^{h\times w\times c_i}$ and
filters $W\in\bbF^{c_o\times f\times f\times c_i}$.
Let $h_o=h-f+1$ and $w_o=w-f+1$.
Define $A\in\bbF^{c_of^2\times c_i}$ and
$B\in\bbF^{c_i\times hw}$ by
\[
A[(o,i,j),k]=W[o,i,j,k],\qquad
B[k,(u,v)]=X[u,v,k],
\]
where $o\in[c_o]$, $i,j\in[f]$, $k\in[c_i]$,
$u\in[h]$, and $v\in[w]$.
Tuple indices are flattened using fixed bijections.
Let $\widehat C=AB$. Then
\[
\widehat C[(o,i,j),(u,v)]
=\sum_{k=1}^{c_i}W[o,i,j,k]X[u,v,k].
\]
The convolution output is recovered as
\[
C[o,p,q]=\sum_{i,j\in[f]}
\widehat C[(o,i,j),(p+i-1,q+j-1)]
\]
for $(p,q)\in[h_o]\times[w_o]$.

A convolution triple is obtained from
a matrix triple of dimensions
$(c_of^2\times c_i)\cdot(c_i\times hw)$
by locally reshaping the input shares and summing the product
shares, without additional communication.

\end{document}